\documentclass[pdflatex,sn-mathphys-num,iicol]{sn-jnl}

\usepackage{graphicx}
\usepackage{float}
\usepackage{amsmath,amssymb}
\usepackage{amsthm}
\usepackage[title]{appendix}
\usepackage{booktabs}
\usepackage{bm}
\graphicspath{{figures/}}

\theoremstyle{thmstyleone}
\newtheorem{proposition}{Proposition}

\newcommand{\dd}{\mathrm{d}}
\newcommand{\ii}{\mathrm{i}}
\newcommand{\Oh}{\Omega_h}
\newcommand{\bstar}{\beta_*}
\newcommand{\bc}{\beta_c}
\newcommand{\re}{\operatorname{Re}}
\newcommand{\im}{\operatorname{Im}}
\newcommand{\uniformfig}[1]{\includegraphics[width=\linewidth]{#1}}

\begin{document}

\title[Superradiant instability of a Lorentz-violating scalar overtone on the rotating BTZ black hole]{Superradiant instability of a Lorentz-violating scalar overtone on the rotating BTZ black hole}

\author[1]{\fnm{Ram\'on} \sur{B\'ecar}}\email{rbecar@uct.cl}

\author*[1]{\fnm{Felipe} \sur{Moncada}}\email{fmoncada@uct.cl}

\affil[1]{\orgdiv{Departamento de Ciencias Matem\'aticas y F\'isicas, Facultad de Ingenier\'ia}, \orgname{Universidad Cat\'olica de Temuco}, \orgaddress{\street{Montt 56, Casilla 15-D}, \city{Temuco}, \country{Chile}}}

\abstract{\unboldmath%
We study a massive scalar field on the rotating Ba\~nados--Teitelboim--Zanelli (BTZ) black hole coupled directly to a prescribed unit timelike vector (aether) through the kinetic term $\beta\,u^a u^b\nabla_a\Phi\nabla_b\Phi$. The aether is aligned with a regular maximal foliation, and the scalar then propagates on an effective, stationary and axisymmetric metric with a scalar horizon that differs from the Killing horizon and a propagation speed $c_\Phi=1/\sqrt{1+\beta}$ in the aether frame. For scalar masses in the range $-1<\mu^2L^2<0$, keeping the Neumann ($\Delta_-$) quantisation fixed at the conformal boundary, we prove that no mode can grow as long as $v_H\equiv\Omega_hL/c_\Phi\le1$, where $\Omega_h$ is the angular velocity of the scalar horizon; this gives a closed-form exclusion threshold $\beta_c$, so that $\beta>\beta_c$ is a necessary, but not sufficient, condition for instability. Beyond this threshold we compute synchronised scalar clouds with arbitrary-precision shooting and an independent Chebyshev collocation code, and follow quasinormal branches continuously in $\beta$. For azimuthal number $k=4$, the branch that starts at the exact first BTZ overtone crosses into the upper half plane at a one-node cloud, $\beta_*=0.571375391$ for $J=0.999$ and $\mu^2L^2=-3/4$, where the horizon energy flux changes sign. The fundamental $k=4$ branch becomes unstable earlier, at a zero-node cloud. Finally, we derive the large-$k$ expansion
$\beta_{\rm cloud}=\beta_c+C_1/k+C_2/k^2+O(k^{-3})$
in closed form and check it against clouds up to $k=1024$.}


\maketitle

\section{Introduction}\label{sec:intro}

Rotating black holes in anti-de Sitter (AdS) space are a natural laboratory for superradiance: the timelike conformal boundary acts as a reflecting mirror, and waves amplified by the ergoregion can be trapped and amplified again, producing the AdS analogue of the ``black hole bomb'' \cite{Cardoso2004bomb,Brito2020superradiance}. For Kerr--AdS black holes the onset of this instability is tied to the Hawking--Reall threshold $\Omega_H L=1$ \cite{Hawking1999}: when the horizon angular velocity measured in units of the AdS radius exceeds one, the co-rotating Killing field fails to be timelike near infinity. Rigorous work has recently shown that stationary modes accumulate at this threshold for large azimuthal numbers \cite{Graf2025}.

The three-dimensional BTZ black hole \cite{BTZ1992,BHTZ1993} is special in this respect, and its quasinormal spectrum is a standard benchmark for black hole perturbation theory \cite{Berti2009,Konoplya2011}. With the standard Dirichlet (or Neumann) quantisation of a massive scalar the quasinormal spectrum is known in closed form \cite{Cardoso2001BTZ,Birmingham2001} and all modes decay, because $\Omega_H L=r_-/r_+<1$ for every non-extremal black hole. Superradiant instabilities can nevertheless be induced by changing the boundary condition: Dappiaggi et al.~\cite{Dappiaggi2018} showed that Robin boundary conditions allow superradiant, and in part unstable, modes of massive scalars on BTZ. More recently, stationary scalar clouds and scalar quasinormal modes have been analysed on rotating BTZ-like geometries sourced by Lorentz-violating fields, such as Einstein--bumblebee \cite{Chen2023bumblebee} and Kalb--Ramond \cite{Xia2025KR,Ding2026KRclouds} black holes, where the Lorentz violation enters through the background metric.

Lorentz violation also enters the dynamics of matter fields directly (see Ref.~\cite{Mattingly2005} for a review of its tests). In effective field theory, spin-independent Lorentz violation for scalars is encoded in a symmetric background tensor contracting the kinetic term \cite{Colladay1998,Edwards2018}, and aether-like couplings of the form $(u\cdot\partial\Phi)^2$ are a standard example \cite{Erdas2024}. In gravitational settings with a dynamical preferred frame, such as Einstein--aether theory \cite{Jacobson2001,Jacobson2008} or Ho\v{r}ava gravity \cite{Horava2009,Blas2010}, the scalar sector generically acquires a frame-dependent propagation speed and its own causal horizon \cite{Franchini2017,Sotiriou2014}. Scalar and electromagnetic quasinormal ringing in such backgrounds has been studied extensively \cite{Ding2017aether,Xiong2022,Lasky2010,Magalhaes2026}, often with the Lorentz violation entering through the metric \cite{Ding2015charged,Foster2005}, although effective metrics controlled by the aether have also been considered \cite{Balakin2024}. In rotating Ho\v{r}ava--AdS black holes in three dimensions, the scalar spectrum was found to be stable under Dirichlet and Neumann boundary conditions~\cite{Becar2020Horava}.

In this work we isolate a different mechanism. We keep the BTZ metric of general relativity and the Neumann ($\Delta_-$) quantisation fixed, and couple the scalar to a prescribed aether field through the kinetic term $\beta\,u^au^b\nabla_a\Phi\nabla_b\Phi$. Such a coupling cannot be removed by a field redefinition of the scalar; it is equivalent to propagation on an effective metric whose light cones are narrower than those of $g_{ab}$ for $\beta>0$. The effective metric has its own (scalar) horizon, whose angular velocity $\Oh$ differs from the Killing horizon value. The relevant dimensionless quantity is then not $\Omega_H L$ but
\begin{equation}
v_H=\frac{\Oh L}{c_\Phi},\qquad c_\Phi=\frac{1}{\sqrt{1+\beta}},\label{eq:vH-intro}
\end{equation}
the horizon angular velocity measured in units of the scalar propagation speed in the aether frame.

Our results are the following. (i) We prove that for $v_H\le1$ the Neumann problem admits neither growing modes nor nontrivial synchronised clouds, which gives a closed-form exclusion threshold $\bc(J)$; exceeding this threshold is necessary, but not sufficient, for instability. (ii) Above $\bc$ we find synchronised scalar clouds, i.e. real-frequency Neumann modes with $\omega=k\Oh$, and verify that they are the zero-crossings of quasinormal branches. For $k=4$ we continue the branch starting at the exact first BTZ overtone ($n=1$) and show that it crosses into the upper half plane at a one-node cloud, with a reversal of the energy flux through the scalar horizon. The fundamental ($n=0$) $k=4$ branch, however, crosses earlier, at a zero-node cloud. The excited crossing persists at several additional values of the mass and rotation. (iii) For large $k$ the zero-node cloud couplings accumulate at $\bc$ from above, and we compute the first two coefficients of the $1/k$ expansion in closed form.

Against the established literature on BTZ superradiance, alternative AdS quantisations, scalar clouds and Lorentz-violating BTZ-like spectra, the contribution of the present work is to isolate the effect of a direct kinetic aether coupling while keeping the physical BTZ metric and the Neumann boundary condition fixed. This allows us to derive a causal exclusion criterion in terms of $v_H$, trace an excited quasinormal branch through a synchronised cloud to the exact BTZ spectrum, and obtain the large-$k$ cloud thresholds analytically. Throughout, the scalar is a test field on a prescribed background: we neglect backreaction and do not evolve the metric or preferred field.

The paper is organised as follows. Section~\ref{sec:model} introduces the background, the aether and the effective metric. Section~\ref{sec:radial} derives the radial problem and the boundary conditions. Section~\ref{sec:bound} contains the causal stability proposition. Section~\ref{sec:numerics} presents the numerical methods and results, and Sect.~\ref{sec:largek} the large-$k$ asymptotics. We discuss the results and conclude in Sect.~\ref{sec:discussion}. The appendices collect the local cloud-crossing identity and the numerical and asymptotic details used in the validation.

\section{The model}\label{sec:model}

\subsection{Background and aether}

We use the signature $(+,-,-)$ and set $M=L=1$. The rotating BTZ metric is \cite{BTZ1992,BHTZ1993}
\begin{equation}
\dd s_g^2=f(r)\,\dd t^2-\frac{\dd r^2}{f(r)}-r^2\left(\dd\phi-\Omega(r)\,\dd t\right)^2,\label{eq:btz}
\end{equation}
with
\begin{equation}
f(r)=r^2-1+\frac{J^2}{4r^2},\qquad \Omega(r)=\frac{J}{2r^2},\label{eq:f-Omega}
\end{equation}
and $0<J<1$. The Killing horizons are at $r_\pm^2=(1\pm\sqrt{1-J^2})/2$, and the Killing horizon angular velocity is $\Omega_H=\frac{J}{2r_+^2}=\frac{r_{-}}{r_{+}}<1$.

We prescribe a unit timelike vector field $u^a$, $g_{ab}u^au^b=1$, which is hypersurface orthogonal, stationary and axisymmetric, and orthogonal to a maximal foliation (extrinsic curvature $K=\nabla_au^a=0$). In the chart of Eq.~(\ref{eq:btz}) we take
\begin{equation}
u_a\,\dd x^a=U(r)\,\dd t+\frac{S(r)}{f(r)}\,\dd r,\qquad U^2=f+S^2 ,\label{eq:aether}
\end{equation}
where the second relation follows from the normalisation condition
$u\cdot u=1$. The maximal-slicing condition fixes $rS=a_u$, with
$a_u$ constant. Regularity of the limiting leaf requires the resulting
function
\[
U^2=f+\frac{a_u^2}{r^2}
\]
to have a double zero inside the black hole. This selects
\begin{equation}
U(r)=\frac{r^2-\tfrac12}{r},\qquad S(r)=\frac{a_u}{r},\qquad a_u^2=\frac{1-J^2}{4},\label{eq:US}
\end{equation}
so that the limiting maximal leaf sits at $r^2=1/2$, where $U=0$.

Although $u^a$ is treated here as a prescribed background field, the profile in Eq.~(\ref{eq:US}) is not ad hoc. It coincides with a special sector of the rotating infrared Ho\v{r}ava solution presented in Ref.~\cite{Sotiriou2014}. Setting $\eta_H=0$, $\xi_H=1$, $b_u=0$, $\Lambda=-1$, and $M=1$ in their Eqs. (31)–(34) reproduces the BTZ metric together with $u_r=\frac{a_u}{rf}$ and $u_t^2=f+\frac{a_u^2}{r^2}$. The corresponding regularity condition, Eq.~(71), then gives $r_u^2=1/2$ and $a_u^2=(1-J^2)/4$, exactly matching
Eq.~(\ref{eq:US}). This provides a dynamical motivation for the preferred foliation used here, while our analysis itself remains restricted to scalar perturbations on a fixed $(g_{ab},u^a)$ background.

\subsection{Scalar field and effective metric}

We consider a massive scalar field whose kinetic term is directly coupled to the preferred timelike direction $u^a$. Its action is
\begin{equation}
\begin{split}
S_\Phi=\frac12\int \dd^3x\,\sqrt{-g}\,
\Bigl[&
\left(g^{ab}+\beta u^au^b\right)\nabla_a\Phi\nabla_b\Phi\\
&-\mu^2\Phi^2
\Bigr],
\end{split}
\end{equation}
where the dimensionless coupling $\beta$ controls the departure from Lorentz-invariant propagation; throughout this work we restrict to $\beta\ge0$. Varying the action with respect to $\Phi$ gives
\begin{equation}
\nabla_a\!\left[\left(g^{ab}+\beta\,u^au^b\right)\nabla_b\Phi\right]+\mu^2\Phi=0.
\label{eq:kg}
\end{equation}
Thus, the Lorentz violation enters through the scalar kinetic operator, while the physical gravitational background remains the BTZ metric $g_{ab}$.

Defining
\begin{equation}
D=1+\beta,\qquad G^{ab}=g^{ab}+\beta u^au^b,
\label{eq:Ginv}
\end{equation}
the tensor $G^{ab}$ acts as an inverse effective metric for the scalar characteristics. Using $u^au_a=1$, its inverse and determinant are
\begin{equation}
G_{ab}=g_{ab}-\frac{\beta}{D}\,u_au_b,
\qquad
\det G=\frac{\det g}{D}.
\label{eq:Glow}
\end{equation}
Since $\beta$, and hence $D$, is constant, one has
$\sqrt{-G}=\sqrt{-g}/\sqrt D$; thus, Eq.~(\ref{eq:kg}) is exactly equivalent to the Klein--Gordon equation
$\Box_G\Phi+\mu^2\Phi=0$ associated with the effective metric $G_{ab}$. The Lorentz-violating scalar may therefore be regarded as a minimally coupled Klein--Gordon field propagating on the effective geometry $G_{ab}$, while the physical gravitational background remains $g_{ab}$.

To determine the characteristic speed, consider the local rest frame of the aether. In the high-frequency limit, the dispersion relation following from Eq.~(\ref{eq:kg}) is
\[
D\,\omega_{\rm loc}^2
=
|\bm{k}_{\rm loc}|^2+\ldots,
\]
so that
\[
c_\Phi=\frac{1}{\sqrt D}
=\frac{1}{\sqrt{1+\beta}}.
\]
Hence, for $\beta>0$, the scalar is subluminal with respect to the physical metric and the effective null cone lies inside the BTZ light cone.

Substituting the aether profile of Eq.~(\ref{eq:US}) into Eq.~(\ref{eq:Glow}) produces a $\dd t\,\dd r$ cross term. After $r$-dependent redefinitions of the time and azimuthal coordinates that remove this term while preserving the combination $\dd\phi-\Omega\,\dd T$, the effective line element takes the stationary form
\begin{equation}
\dd s_G^2
=
\frac{F}{D}\,\dd T^2
-\frac{\dd r^2}{F}
-r^2\left(\dd\phi-\Omega\,\dd T\right)^2,
\label{eq:Gmetric}
\end{equation}
where $\Omega(r)$ is the same function defined in Eq.~(\ref{eq:f-Omega}), and
\begin{equation}
F(r)
=
f(r)-\beta S(r)^2
=
r^2-1+\frac{J^2-\beta(1-J^2)}{4r^2}.
\label{eq:F}
\end{equation}
It is useful to write
\[
r^2F=(y-y_+)(y-y_-),
\qquad
y=r^2,
\]
with
\begin{equation}
y_\pm=\frac{1\pm\delta}{2},
\qquad
\delta=\sqrt{D(1-J^2)}.
\label{eq:ypm}
\end{equation}

\subsection{Scalar horizon and the parameter $v_H$}

Since the scalar characteristics are governed by the effective metric
$G_{ab}$, the relevant horizon for scalar propagation is not the BTZ
Killing horizon $r_+$, but the outer null surface of the effective
geometry defined by $F(h)=0$. Using Eq.~(\ref{eq:ypm}), its radius is
\begin{equation}
h^2=y_+
=
\frac{1+\sqrt{(1+\beta)(1-J^2)}}{2}
\ge r_+^2 .
\label{eq:h}
\end{equation}
Thus, for $\beta>0$, the scalar horizon generally lies outside the
BTZ Killing horizon, while $h=r_+$ is recovered in the Lorentz-invariant
limit $\beta\to0$.

The corresponding horizon generator is the co-rotating Killing field
\[
\chi=\partial_T+\Omega_h\partial_\phi ,
\]
with angular velocity and surface gravity
\begin{equation}
\Omega_h=\frac{J}{2h^2},
\qquad
\kappa=\frac{F'(h)}{2\sqrt D}.
\label{eq:Oh-kappa}
\end{equation}
Since the scalar propagation speed in the aether frame is
$c_\Phi=1/\sqrt D$, it is natural to introduce the dimensionless
parameter
\begin{equation}
v_H
\equiv
\frac{\Omega_h}{c_\Phi}
=
\sqrt D\,\Omega_h
=
\frac{\sqrt D\,J}
{1+\sqrt{D(1-J^2)}} .
\label{eq:vH}
\end{equation}
In the units $L=1$ used throughout this work, $v_H$ therefore compares
the rotational scale of the scalar horizon with the characteristic
propagation speed of the scalar field.

The generator $\chi$ is null at $r=h$. To determine whether it remains
timelike throughout the scalar exterior, we examine its norm away from
the horizon. With respect to the effective metric,
\begin{equation}
N_\chi
\equiv
G_{ab}\chi^a\chi^b
=
\frac{F}{D}
-r^2(\Omega_h-\Omega)^2 .
\end{equation}
Using Eq.~(\ref{eq:ypm}), this norm factorises as
\begin{equation}
r^2N_\chi
=
(y-y_+)
\left[
\frac{y(1-v_H^2)}{D}
+\Omega_h^2y_+
-\frac{y_{-}}{D}
\right].
\label{eq:Nchi}
\end{equation}
At the scalar horizon $y=y_+$, the first factor vanishes, as required,
while the expression in brackets evaluates to
\[
\frac{\delta}{D}>0.
\]
For $y>y_+$ the causal character of
$\chi$ is controlled entirely by the bracket in
Eq.~(\ref{eq:Nchi}). Its slope with respect to $y$ is
\[
\frac{1-v_H^2}{D}.
\]
Hence, if $v_H\le1$, the bracket remains positive throughout the
exterior region and therefore
\[
N_\chi>0,
\qquad r>h,
\]
so that $\chi$ is timelike everywhere outside the scalar horizon.
Conversely, if $v_H>1$, the bracket decreases with $y$ and eventually
becomes negative. The co-rotating Killing field then becomes spacelike
sufficiently far from the horizon and remains so towards the conformal
boundary. This is directly analogous to the loss of the globally
timelike Hawking--Reall Killing field in Kerr--AdS above the
corresponding causal threshold~\cite{Hawking1999}.

The condition $v_H=1$ therefore defines a natural causal threshold for the scalar sector.
Since $v_H$ increases monotonically with $\beta$, this condition
determines a unique critical coupling given by
\begin{equation}
\beta_c(J)
=
\frac{1}
{\left(J-\sqrt{1-J^2}\right)^2}
-1,
\qquad
J>\frac{1}{\sqrt2}.
\label{eq:betac}
\end{equation}
For $J\le1/\sqrt2$, instead, one has $v_H<1$ for all $\beta\ge0$,
and the causal threshold cannot be reached.

For the nearly extremal value $J=0.999$ used in the numerical analysis,
the analytic expression (\ref{eq:betac}) gives
\begin{equation}
\beta_c \simeq 0.098094 .
\label{eq:betac-num}
\end{equation}
The same value is independently recovered by solving
$v_H(\beta)=1$ numerically. At $\beta=0$ one recovers
$v_H=\Omega_H=r_-/r_+<1$, as expected for the standard BTZ case.

Thus, $\beta_c$ defines the causal threshold of the scalar sector.
As will be shown in Sect.~\ref{sec:bound}, for the Neumann problem this
threshold becomes an exclusion bound: for $\beta\leq\beta_c$ growing
modes and nontrivial synchronised clouds are ruled out, whereas
$\beta>\beta_c$ is only a necessary condition for instability.

\section{Radial problem}\label{sec:radial}

\subsection{Radial equation and boundary conditions}

For the stationary and axisymmetric background considered here, the scalar field can be decomposed as
\[
\Phi=e^{-\ii\omega T+\ii k\phi}R(r),
\qquad
k\in\mathbb Z,
\]
so that modes with $\im\omega>0$ grow exponentially in time.
Equation~(\ref{eq:kg}) then reduces to
\begin{equation}
\frac1r\frac{\dd}{\dd r}
\left(
rF\frac{\dd R}{\dd r}
\right)
+
\left[
\frac{D(\omega-k\Omega)^2}{F}
-\frac{k^2}{r^2}
-\mu^2
\right]R=0.
\label{eq:radial}
\end{equation}
For $\beta=0$ this is the standard BTZ radial equation. The
Lorentz-violating coupling enters the spectral problem in two
distinct ways: through the factor $D=1+\beta$ multiplying the
frequency term, which reflects the modified propagation speed
$c_\Phi=1/\sqrt D$, and through the effective lapse $F(r)$, which
determines the position of the scalar horizon.

It is useful to note that, in the parameter sector
\[
C\equiv J^2-\beta(1-J^2)>0,
\]
the radial problem can be mapped onto the rotating Kalb--Ramond
BTZ-like scalar problem of
Refs.~\cite{Xia2025KR,Ding2026KRclouds}. Introducing
\[
\tau=\frac{T}{\sqrt D},
\]
the corresponding parameter dictionary is
\begin{equation}
\begin{aligned}
M_{\rm KR}&=1,
&
j_{\rm KR}&=\sqrt D\,J,
\\
1+\ell_{\rm KR}
&=
\frac{D J^2}{C},
&
\lambda_{\rm KR}^2
&=
\frac{C}{D J^2},
\end{aligned}
\label{eq:krdict1}
\end{equation}
together with
\begin{equation}
\omega_{\rm KR}
=
\sqrt D\,\omega,
\qquad
\mu_{\rm KR}^2
=
\lambda_{\rm KR}^2\mu^2 .
\label{eq:krdict2}
\end{equation}
Under this identification, the radial equations and asymptotic
exponents agree, and the Neumann boundary condition is preserved.
This correspondence concerns only the scalar test-field problems:
the underlying gravitational theories and the physical origin of
the Lorentz-violating parameters remain distinct. In particular,
the physical geometry in the present work remains exactly BTZ,
whereas the Lorentz violation enters through the scalar kinetic
operator. The restriction $C>0$ is required for the Kalb--Ramond
dictionary to remain within its standard real parameter sector.
All numerical results presented below also lie within this sector,
although neither the scalar spectral problem nor the causal analysis
of the present model intrinsically requires $C>0$.

We now specify the boundary conditions defining the spectral
problem. At the scalar horizon $r=h$, we impose purely ingoing
behaviour with respect to the effective metric $G_{ab}$,
\begin{equation}
\begin{aligned}
R&\sim(r-h)^{\rho},
\\
\rho&=
-\frac{\ii\sqrt D\,(\omega-k\Omega_h)}{F'(h)}
=
-\frac{\ii(\omega-k\Omega_h)}{2\kappa}.
\end{aligned}
\label{eq:horizon}
\end{equation}
The relevant frequency at the horizon is therefore the co-rotating
combination $\omega-k\Omega_h$.

Near the conformal boundary, the two independent asymptotic
behaviours are
\begin{equation}
\begin{gathered}
R\simeq
A\,r^{-\Delta_-}
+
B\,r^{-\Delta_+},
\\
\Delta_\pm=1\pm\nu,
\qquad
\nu=\sqrt{1+\mu^2}.
\end{gathered}
\label{eq:asympt}
\end{equation}
The asymptotic exponents do not depend on $\beta$, since
$F\simeq r^2$ at large $r$ and the frequency-dependent term is
subleading. For $0<\nu<1$ both falloffs are normalisable and a
boundary condition must be specified~\cite{Ishibashi2004}. More
generally, Robin conditions interpolate between the two admissible
quantisations~\cite{Dappiaggi2018}. Throughout this work we impose
the Neumann ($\Delta_-$) quantisation
\[
B=0.
\]

Our reference calculations use
\[
\mu^2=-\frac34,
\qquad
\nu=\frac12,
\qquad
\Delta_-=\frac12,
\qquad
\Delta_+=\frac32.
\]
The reference mass $\mu^2=-3/4$ lies above the Breitenlohner--Freedman bound
$\mu^2\ge-1$. Unless otherwise stated, we take $J=0.999$, corresponding
to a nearly extremal BTZ black hole, and vary $\beta$ continuously from BTZ point $\beta=0$. Section~\ref{sec:robustness} examines the
persistence of the one-node crossing at additional values of $J$
and $\nu$.

At $\beta=0$ the Neumann quasinormal spectrum is known exactly
\cite{Cardoso2001BTZ,Birmingham2001}. The left-moving family is
\begin{equation}
\omega_{n,L}
=
k-\ii\sqrt{1-J}\,(2n+1-\nu),
\label{eq:btz-qnm}
\end{equation}
with $n=0,1,2,\ldots$. The right-moving family is
\[
\omega_{n,R}
=
-k-\ii\sqrt{1+J}\,(2n+1-\nu).
\]
We use Eq.~(\ref{eq:btz-qnm}) both as a benchmark for the numerical
methods and as the starting point for the continuation in $\beta$.
The integer $n$ is the overtone number at $\beta=0$.

\subsection{Energy flux and synchronised clouds}

The Killing energy associated with $\partial_T$ that crosses the
scalar horizon has the sign of
\begin{equation}
\mathcal F_H
\propto
\re\!\left[
\bar\omega\,(\omega-k\Omega_h)
\right]
=
\omega_I^2
+
\omega_R(\omega_R-k\Omega_h),
\label{eq:flux}
\end{equation}
where $\omega=\omega_R+\ii\omega_I$ and $\bar{\omega}$ denotes its
complex conjugate.

For real frequencies this reduces to the usual superradiant
condition
\[
0<\omega_R<k\Omega_h,
\]
for which $\mathcal F_H<0$. The negative horizon flux corresponds
to the extraction of Killing energy from the rotating scalar
horizon.

The boundary between absorption and superradiant extraction is
defined by the synchronisation condition
\begin{equation}
\omega=k\Omega_h(\beta).
\label{eq:sync}
\end{equation}
A synchronised scalar cloud is a real-frequency solution satisfying
Eq.~(\ref{eq:sync}), together with regularity at the scalar horizon
and the Neumann condition at the AdS boundary. At synchronisation,
the horizon exponent in Eq.~(\ref{eq:horizon}) vanishes,
\[
\rho=0,
\]
and the regular scalar configuration is stationary with respect to
the co-rotating horizon generator
\[
\chi=\partial_T+\Omega_h\partial_\phi.
\]

For fixed $k$ and $J$, the cloud condition provides one real
constraint on the coupling $\beta$. We normalise the regular
solution at the horizon, integrate it towards the AdS boundary, and
extract the asymptotic coefficients $A(\beta)$ and $B(\beta)$ in
Eq.~(\ref{eq:asympt}). It is convenient to introduce the bounded,
pole-free cloud function
\begin{equation}
\mathcal B(\beta)
=
\frac{B(\beta)}
{\sqrt{A(\beta)^2+B(\beta)^2}},
\label{eq:cloudfn}
\end{equation}
whose zeros determine the Neumann scalar clouds.

Since a cloud satisfies
\[
\omega_I=0,
\qquad
\omega_R=k\Omega_h,
\]
it represents a marginal configuration separating the absorptive
and superradiant regimes. A quasinormal branch can therefore cross
the real-frequency axis at a cloud. Whether the branch actually
enters the unstable half plane, $\omega_I>0$, must be established
by following the full complex spectrum across the crossing.
\section{Causal stability bound}\label{sec:bound}

The mode analysis rests on a renormalised energy identity. Let $\Delta=\Delta_-$, so that $\mu^2=\Delta(\Delta-2)$, and define
\begin{equation}
p(r)=\left(r^2-y_-\right)^{-\Delta/2}.\label{eq:p}
\end{equation}
Using the factorised form of $F$ given in Eq.~(\ref{eq:ypm}), direct
differentiation of Eq.~(\ref{eq:p}) yields
\begin{equation}
\frac1r\left(rFp'\right)'=V_0\,p,\qquad V_0=\mu^2-\frac{\Delta^2\,\delta}{r^2-y_-}.\label{eq:V0}
\end{equation}
Writing $R=p\,\psi$ and using Eq.~(\ref{eq:V0}), the radial equation becomes
\begin{equation}
\left(rFp^2\psi'\right)'+rp^2\left[\frac{D(\omega-k\Omega)^2}{F}-W\right]\psi=0,\label{eq:psi}
\end{equation}
with
\begin{equation}
W(r)=\frac{k^2}{r^2}+\frac{\Delta^2\,\delta}{r^2-y_-}>0\qquad(r>h).\label{eq:W}
\end{equation}
The function $p$ reproduces the leading Neumann falloff, $p\sim r^{-\Delta_-}$, so a Neumann mode has $\psi\to A$ with $\psi'=O(r^{-3})$, while the $B$ mode contributes $\psi'\sim-2\nu B\,r^{-2\nu-1}$. As a consequence, the boundary term $rFp^2\bar\psi\psi'$ tends to $-2\nu\bar AB$ at infinity and vanishes for $B=0$. The mass term has been absorbed into the positive potential $W$, which is the renormalisation needed for the $\Delta_-$ quantisation.

\begin{proposition}[Causal exclusion bound]\label{prop:stab}
Let $0<\nu<1$, $\beta\ge0$ and $v_H\le1$. Then the Neumann problem admits neither (i) a nontrivial ingoing mode with $\omega_I>0$ nor (ii) a nontrivial synchronised cloud with $\omega=k\Oh$.
\end{proposition}

\begin{proof}
Assume $\omega_I>0$ and set $\varpi=\omega-k\Oh$ and $g(r)=k[\Oh-\Omega(r)]$, so that $\omega-k\Omega=\varpi+g$. By Eq.~(\ref{eq:horizon}), $|\psi|\sim(r-h)^{\sqrt D\,\omega_I/F'(h)}\to0$ at the horizon, so the boundary term there vanishes, as it does at infinity for $B=0$. Multiplying Eq.~(\ref{eq:psi}) by $\bar\psi$ and integrating over $(h,\infty)$ gives
\begin{equation}
\mathcal K+\mathcal P=\int_h^\infty\!\dd r\,\frac{rp^2D}{F}(\varpi+g)^2|\psi|^2,\label{eq:id1}
\end{equation}
with $\mathcal K=\int rFp^2|\psi'|^2\,\dd r\ge0$ and $\mathcal P=\int rp^2W|\psi|^2\,\dd r>0$. All integrals converge because $|\psi|^2/F$ is integrable at $r=h$ when $\omega_I>0$. Multiplying Eq.~(\ref{eq:id1}) by $\bar\varpi$ and taking the imaginary part, and using $\im[\bar\varpi(\varpi+g)^2]=\omega_I(|\varpi|^2-g^2)$, we get
\begin{equation}
\omega_I\left[\mathcal K+\int_h^\infty\!\dd r\,rp^2\Big(W-\frac{Dg^2}{F}+\frac{D|\varpi|^2}{F}\Big)|\psi|^2\right]=0 .\label{eq:id2}
\end{equation}
For $k\neq0$, $N_\chi>0$ is equivalent to $Dg^2/F<k^2/r^2$, and Eq.~(\ref{eq:Nchi}) shows that $N_\chi>0$ for all $r>h$ when $v_H\le1$. Hence $W-Dg^2/F>\Delta^2\delta/(r^2-y_-)>0$, the bracket in Eq.~(\ref{eq:id2}) is strictly positive, and $\omega_I=0$, which contradicts the assumption.  For $k=0$, one has $g\equiv0$, so positivity follows directly from $W>0$, leading to
the same contradiction.

At synchronisation $\varpi=0$ and the regular horizon solution has no logarithmic term. The boundary terms therefore vanish at both endpoints, and integrating Eq.~(\ref{eq:psi}) directly gives
\begin{equation}
\mathcal K+\int_h^\infty\!\dd r\,rp^2\left(W-\frac{Dg^2}{F}\right)|\psi|^2=0 .
\label{eq:cloud-exclusion}
\end{equation}
For $v_H\le1$ the integrand is strictly positive by the same estimate, so Eq.~(\ref{eq:cloud-exclusion}) is impossible for a nontrivial cloud.
\end{proof}

The proposition is the Neumann, effective-metric counterpart of the statement that Kerr--AdS black holes with $\Omega_HL<1$ admit a globally timelike Killing field and hence no superradiant instability \cite{Hawking1999}. Two remarks are in order. First, the threshold $\bc$ of Eq.~(\ref{eq:betac}) is an exclusion bound: for $\beta\le\bc$ it excludes both growing modes and synchronised clouds, but it says nothing about whether a mode actually grows for $\beta>\bc$. Whether an instability occurs, and at which $\beta$, is decided numerically in Sect.~\ref{sec:numerics}. Second, the proof uses only $N_\chi>0$ and the sign of $W$, so it applies to every $k$ and every overtone. The axisymmetric sector $k=0$ is covered for all $\beta$, since then $g\equiv0$.

\section{Numerical results}\label{sec:numerics}

\subsection{Methods and benchmarks}

We employ three independent numerical approaches.
\emph{Double-precision shooting} starts from a Frobenius expansion
just outside $r=h$, integrates Eq.~(\ref{eq:radial}) to large radius
with an eighth-order Runge--Kutta scheme (relative tolerance
$\sim10^{-13}$), and extracts the coefficients $(A,B)$ from the two
convergent asymptotic series.
\emph{Arbitrary-precision shooting} is implemented in the compact coordinate $x=h^2/r^2\in(0,1]$, for which all coefficients of the radial equation are polynomial. The solution is propagated from the
horizon Frobenius series to the boundary by Taylor-series analytic continuation using \texttt{mpmath} at $25$--$60$ significant digits and is matched to the boundary Frobenius series, which converge
throughout the exterior region.
Finally, \emph{Chebyshev collocation}, implemented following the
general strategy of Ref.~\cite{Jansen2017}, uses an ingoing-coordinate
formulation regular at both endpoints and Gauss--Lobatto grids with
$N=40,60,80$. For the reference mass $\nu=1/2$ used in the detailed
spectral calculations, the resulting problem is a linear generalized
eigenvalue pencil; details are given in Appendix~\ref{app:cheb}.
The resulting eigenvalues are subsequently polished with the
arbitrary-precision shooting method.
Frequencies are obtained by complex root finding on $B(\omega)/A(\omega)$, and clouds by bracketing sign changes of $\mathcal B(\beta)$ in Eq.~(\ref{eq:cloudfn}), refining with Brent's method, and polishing with \texttt{mpmath.findroot}. Nodes of cloud profiles are counted on $(h,\infty)$.

Table~\ref{tab:btz} benchmarks the three  numerical approaches against the exact Neumann BTZ spectrum, Eq. (\ref{eq:btz-qnm}) at $\beta=0$. The arbitrary precision shooting reproduces the exact frequencies to $10^{-26}$ or better, while the double-precision shooting reaches $10^{-15}$--$10^{-13}$.  Chebyshev collocation with $N=60$ gives errors between $10^{-13}$ and $10^{-9}$ over the modes shown, with the expected degradation for higher overtones.
As an additional numerical consistency check of Proposition~\ref{prop:stab}, we computed the least-damped modes for $k=1,\ldots,6$ at $\beta=\beta_c/2$ and at the exclusion threshold $\beta=\beta_c$. All remain in the lower half of the complex-frequency plane. At $\beta=\beta_c$, the damping becomes very small for increasing $k$, with $ \omega_I\simeq-2.6\times 10^{-5}$ for $k=4$ and $\omega_I\simeq-6.3\times 10^{-8}$ for $k=6$. This behaviour anticipates the accumulation of synchronised clouds near $\beta_c$ discussed in Sect.~\ref{sec:largek}.
\begin{table}[!htb]
\caption{Absolute error of the three numerical methods relative to the exact Neumann BTZ frequencies $\omega_{n,L}$, Eq.~(\ref{eq:btz-qnm}), at $\beta=0$ ($J=0.999$, $\mu^2=-3/4$).}
\label{tab:btz}
\centering
\footnotesize\setlength{\tabcolsep}{2.5pt}
\begin{tabular}{@{}cclccc@{}}
\toprule
$k$ & $n$ & $\omega_{n,L}$ & mp shoot. & float64 & Cheb.\ $N{=}60$\\
\midrule
1 & 0 & $1-0.0158114\,\ii$ & $1.9\times10^{-28}$ & $2.3\times10^{-15}$ & $1.7\times10^{-13}$\\
1 & 1 & $1-0.0790569\,\ii$ & $9.8\times10^{-28}$ & $5.4\times10^{-15}$ & $1.2\times10^{-10}$\\
1 & 2 & $1-0.1423025\,\ii$ & $3.7\times10^{-27}$ & $2.0\times10^{-14}$ & $1.8\times10^{-8}$\\
4 & 2 & $4-0.1423025\,\ii$ & $6.9\times10^{-26}$ & $3.5\times10^{-13}$ & $1.3\times10^{-9}$\\
\bottomrule
\end{tabular}
\end{table}

\subsection{Synchronised clouds}

\begin{figure*}[!t]
\centering
\uniformfig{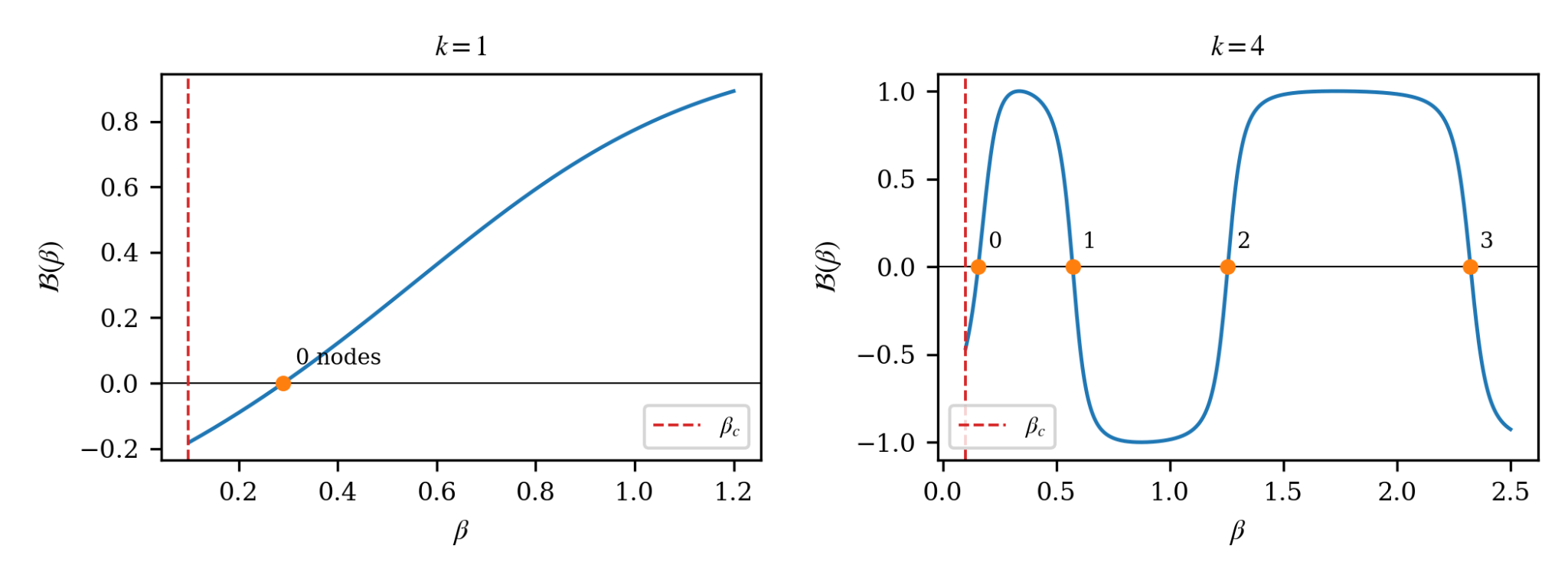}
\caption{Cloud function $\mathcal B(\beta)$, Eq.~(\ref{eq:cloudfn}), evaluated at $\omega=k\Oh(\beta)$ for $k=1$ (left) and $k=4$ (right), with $J=0.999$ and $\mu^2=-3/4$. Zeros correspond to synchronised Neumann clouds. The dashed line marks the causal exclusion threshold $\bc$ of Eq.~(\ref{eq:betac}); no zero exists for $\beta\le\bc$.}
\label{fig:cloudfn}
\end{figure*}

Figure~\ref{fig:cloudfn} shows the cloud function $\mathcal B(\beta)$ for $k=1$ and $k=4$. No zero occurs for $\beta\le\bc$, in agreement with Proposition~\ref{prop:stab}. Above $\bc$ a sequence of zeros appears, each corresponding to a synchronised cloud with one additional radial node. The clouds found for $k=4$ in $\beta\in[0.1,2.5]$ and for $k=1$ in $\beta\in[0.1,1.2]$ are listed in Table~\ref{tab:clouds}. All lie in the region $v_H>1$.

\begin{table*}[!t]
\caption{Synchronised Neumann clouds for $J=0.999$, $\mu^2=-3/4$. The cloud coupling $\bstar$ and the synchronised frequency  $\omega_*=k\Oh(\bstar)$ are obtained independently  with the double- and arbitrary- precision shooting, with agreement at the level of $\lesssim10^{-14}$.}
\label{tab:clouds}
\centering
\small\setlength{\tabcolsep}{8pt}
\begin{tabular}{@{}cclll@{}}
\toprule
$k$ & nodes & $\bstar$ & $\omega_*$ & $v_H$\\
\midrule
1 & 0 & 0.2896433912194823 & 0.9507277665172772 & 1.079670\\
4 & 0 & 0.1555704136710027 & 3.812750422534517 & 1.024652\\
4 & 1 & 0.5713753909809651 & 3.783925270546810 & 1.185830\\
4 & 2 & 1.254722939366389 & 3.744603716667575 & 1.405699\\
4 & 3 & 2.323960398954458 & 3.694819054572784 & 1.684074\\
\bottomrule
\end{tabular}
\end{table*}

The normalised profiles $\sqrt r\,R(r)$ of the four $k=4$ clouds are shown in Fig.~\ref{fig:profiles}. They are regular at the scalar horizon, approach the Neumann falloff $R\propto r^{-1/2}$, and have $0,1,2,3$ radial nodes, respectively. The one-node cloud has
\begin{align}
\bstar&=0.571375390981\nonumber\\
\omega_*&=3.78392527055, \label{eq:cloud-k4}
\end{align}
with a cloud-function residual below $10^{-25}$ and  $\dd\mathcal B/\dd\beta\simeq-15.42$ at the root.

\begin{figure}[!htb]
\centering
\uniformfig{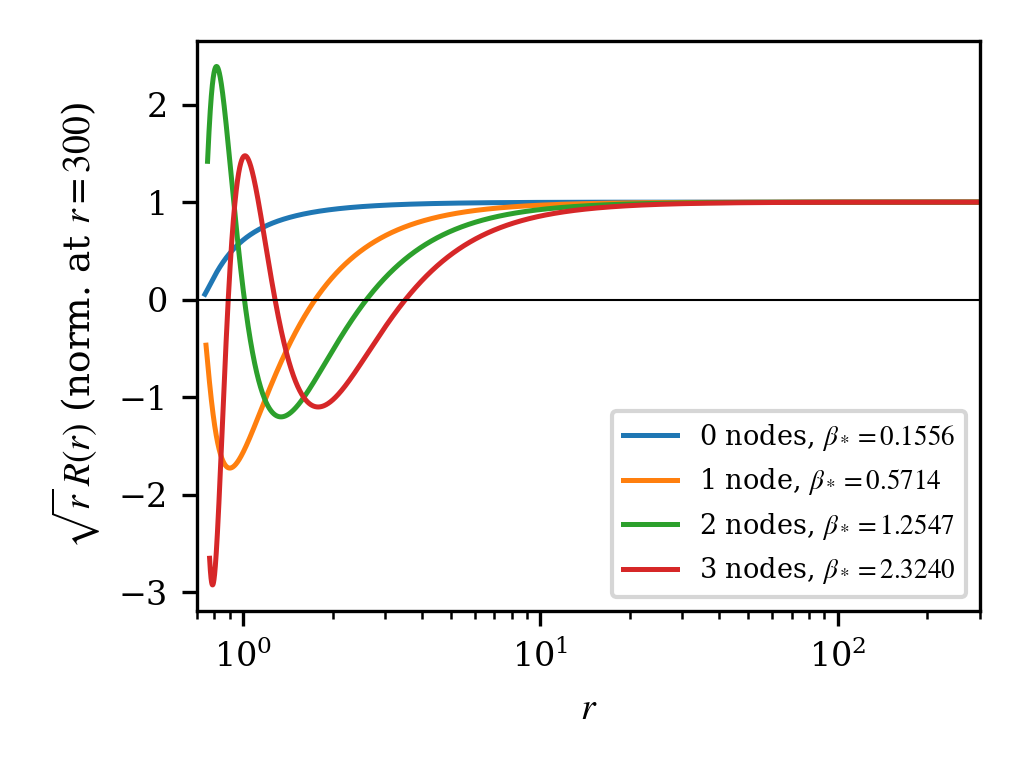}
\caption{Radial profiles $\sqrt r\,R(r)$ of the four $k=4$ clouds listed in Table~\ref{tab:clouds}, normalised at $r=300$. The number of nodes on $(h,\infty)$ increases with $\bstar$.}
\label{fig:profiles}
\end{figure}

\subsection{Clouds as zero-crossings of quasinormal branches}

To establish that the one-node $k=4$ cloud is a genuine instability threshold rather than an isolated real mode, we solve the full complex problem on either side of it. Table~\ref{tab:pm} shows the quasinormal frequency of the relevant branch at $\beta=\bstar\mp0.01$. Below the cloud the mode is damped and carries positive horizon-energy flux, with $\omega_R>k\Oh$. Above the cloud, the mode has $\omega_I>0$, satisfies $0<\omega_R<k\Oh$, and carries negative horizon-energy flux. The two shooting implementations agree  within $10^{-15}$, while Chebyshev collocation at $N=40$, $60$ and $80$ agrees at the level of $\sim10^{-13}$ before polishing. At $\beta=\bstar$ the complex solver recovers the synchronised solution with both $|\omega_I|$ and $|\omega_R-k\Oh|$ below $10^{-25}$. The finite-difference slope is
\begin{equation}
\left.\frac{\dd\omega}{\dd\beta}\right|_{\bstar}=-0.505192576735+7.42083\times10^{-5}\,\ii .\label{eq:slope}
\end{equation}

Its positive imaginary part shows that the branch crosses the real axis transversely into the unstable half plane. The result is reproduced by the perturbative formula of Appendix~\ref{app:slope} with a relative difference of approximately $2\times10^{-6}$.

\begin{table}[!htb]
\caption{Quasinormal frequency of the one-node $k=4$ branch on either side of the cloud (\ref{eq:cloud-k4}), together with $\omega_R-k\Oh$ and the flux combination of Eq.~(\ref{eq:flux}).}
\label{tab:pm}
\centering
\small
\begin{tabular}{@{}lcc@{}}
\toprule
 & $\beta=\bstar-0.01$ & $\beta=\bstar+0.01$\\
\midrule
$\omega_R$ & $3.78897255577$ & $3.77886933777$\\
$\omega_I$ & $-8.80759\times10^{-7}$ & $+6.34453\times10^{-7}$\\
$\omega_R-k\Oh$ & $+4.407\times10^{-3}$ & $-4.418\times10^{-3}$\\
$\mathcal F_H$ comb. & $+1.670\times10^{-2}$ & $-1.670\times10^{-2}$\\
\bottomrule
\end{tabular}
\end{table}

\subsection{Quasinormal-mode branches and instability onset}

Having established the local crossing at the one-node cloud, we now follow the relevant quasinormal branches in $\beta$ in order to identify their BTZ origin and determine which mode becomes unstable first.

\emph{The one-node $k=4$ branch.}
We first continue the $k=4$ mode that crosses at the one-node cloud back to $\beta=0$. Starting from the exact first BTZ overtone
\[
\omega_{1,L}=4-0.0790569415\,\ii ,
\]
we follow the root of $B/A$ in steps of
$\Delta\beta\simeq0.0143$ with the arbitrary-precision shooting method, using the previous roots as predictors. Every point is
independently checked with Chebyshev collocation at $N=60$; the maximum deviation along the branch is $3.2\times10^{-11}$.
An independent double-precision continuation performed in the opposite direction, from $\beta=\bstar$ to $\beta=0$ with half the step size, returns to $\omega_{1,L}$ well beyond the displayed precision, while its distance from neighbouring $\omega_{0,L}$ and
$\omega_{2,L}$ modes remains of order $10^{-2}$.

The continuation is shown in Fig.~\ref{fig:branch4}.
Along the branch, $\omega_I$ increases monotonically from
$-0.0791$ at $\beta=0$, through $-0.0242$ at
$\beta\simeq0.171$ and $-1.3\times10^{-5}$ at
$\beta\simeq0.514$, and changes sign at the one-node cloud $\beta=\bstar$. It reaches $+2.8\times10^{-6}$ at $\beta\simeq0.671$, the largest value followed along this branch.
Meanwhile, $\omega_R$ decreases from its BTZ value and crosses
$k\Omega_h(\beta)$ precisely at the cloud. All computed points below $\bstar$ are damped and have positive horizon-energy flux, whereas
those above $\bstar$ have $\omega_I>0$ and
$\mathcal F_H<0$. Thus, along the continuation path studied, the one-node $k=4$ cloud is the instability threshold of the branch
originating from the $n=1$ BTZ overtone.

\begin{figure*}[!t]
\centering
\uniformfig{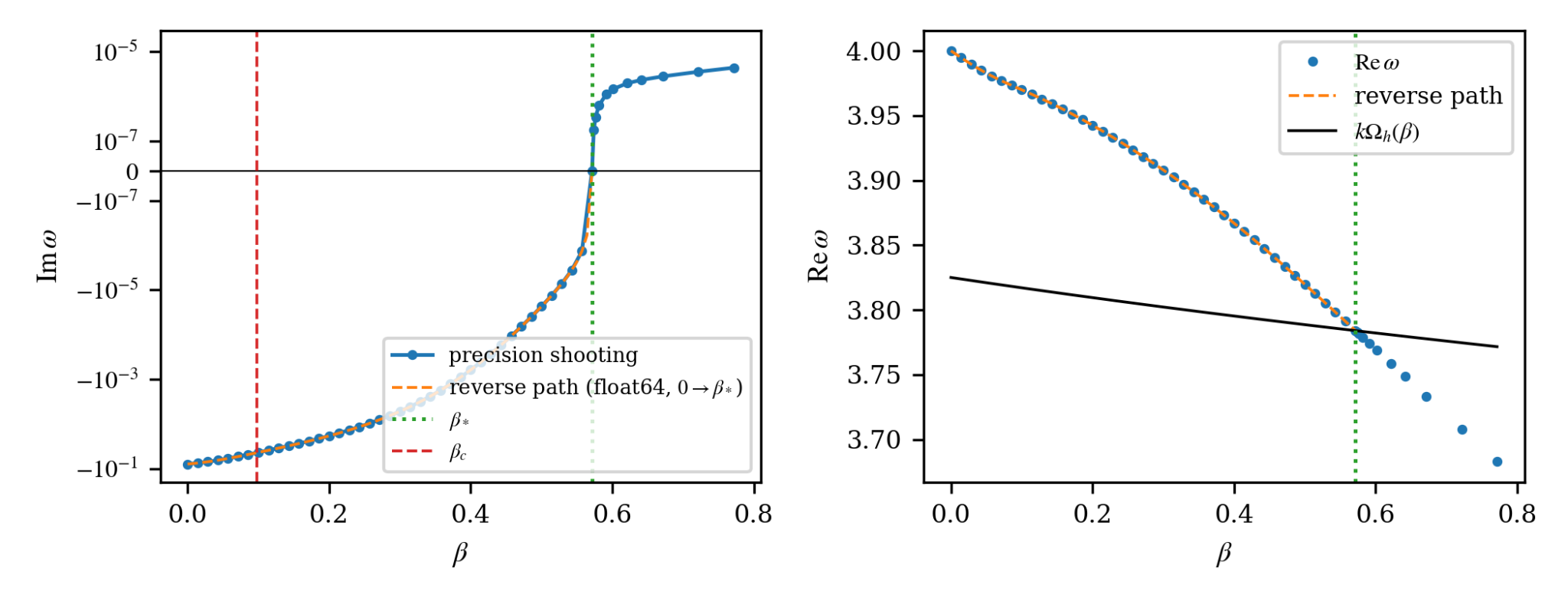}
\caption{Continuation in $\beta$ of the $k=4$ branch that starts at
the exact BTZ overtone
$\omega_{1,L}=4-0.0790569\,\ii$.
Left: $\im\omega$ (symmetric-log scale) from the precision shooting
(dots) and from the reverse double-precision run (dashed).
Right: $\re\omega$ compared with $k\Omega_h(\beta)$.
The branch crosses into the upper half plane at the one-node cloud
$\bstar$ (dotted line); the dashed line marks $\bc$.}
\label{fig:branch4}
\end{figure*}

\begin{figure}[!htb]
\centering
\uniformfig{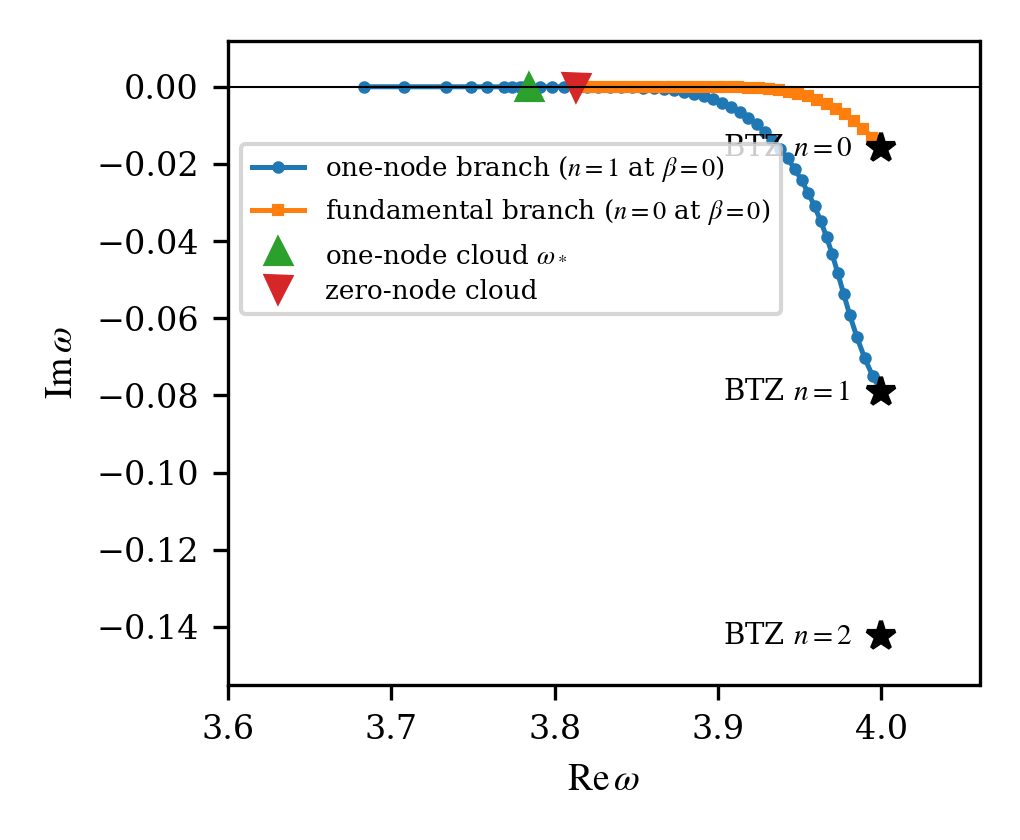}
\caption{The two lowest $k=4$ branches in the complex $\omega$ plane
for increasing $\beta$. The one-node branch starts at
$\omega_{1,L}$ and reaches the real axis at the one-node cloud
(triangle). The fundamental branch starts at
$\omega_{0,L}=4-0.0158114\,\ii$ and reaches the real axis at the
zero-node cloud (inverted triangle), at smaller $\beta$ and larger
$\re\omega$. The exact BTZ frequencies at $\beta=0$ are marked.}
\label{fig:cplane}
\end{figure}

The same continuation is displayed in the complex-frequency plane
in Fig.~\ref{fig:cplane}, together with the fundamental $k=4$ branch.

\emph{The fundamental $k=4$ branch.}
The one-node branch is not the first $k=4$ mode to become unstable.
Continuing the fundamental mode
\[
\omega_{0,L}=4-0.0158114\,\ii
\]
in the same way, we find that it reaches the real-frequency axis at
the zero-node cloud,
\[
\beta=0.155570413671.
\]
The endpoint of the continuation agrees with the independently computed synchronised frequency
\[
\omega=3.81275042253
\]
well beyond the displayed precision. The $k=4$ instability therefore sets in at
$\beta\simeq0.156$, carried by the fundamental mode, whereas the
one-node branch becomes unstable only later, at
$\beta\simeq0.571$.

The two- and three-node clouds of Table~\ref{tab:clouds} provide
additional synchronised thresholds. However, their corresponding complex branches have not been globally continued to $\beta=0$, so
we do not identify them here with higher BTZ overtones. The one-node instability is therefore not the leading instability of
the $k=4$ sector. Its significance is that,
once the causal protection $v_H\le1$ is lost, the superradiant mechanism is not restricted to the fundamental mode and can also
affect an excited BTZ branch.

\begin{figure}[!htb]
\centering
\uniformfig{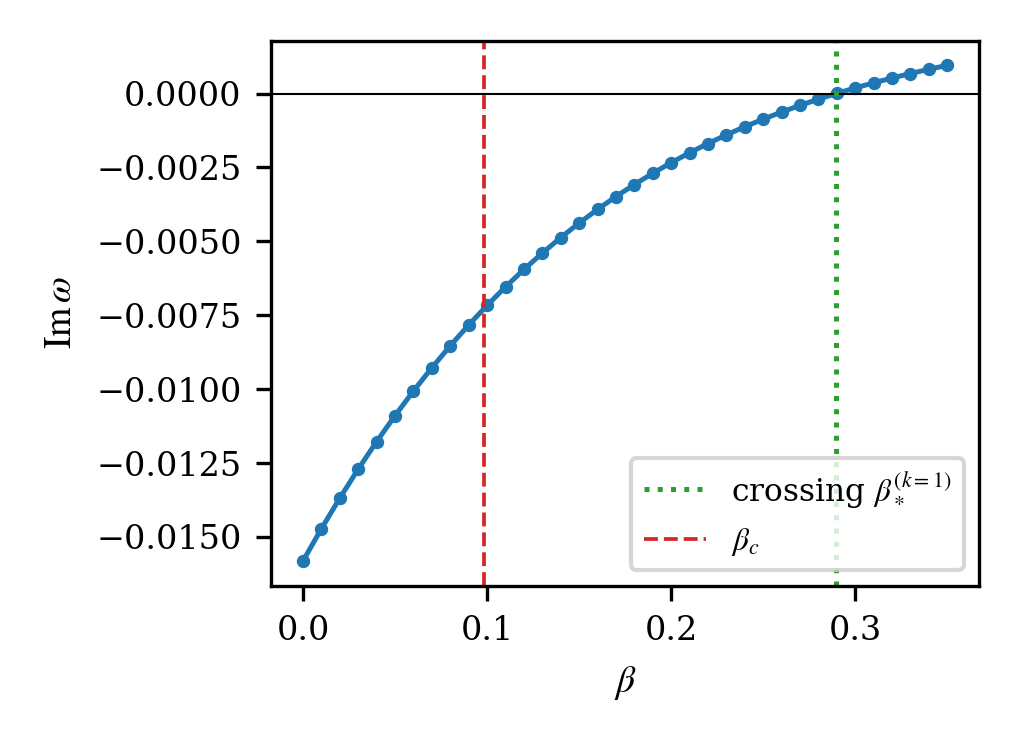}
\caption{Imaginary part of the fundamental $k=1$ branch as a function of $\beta$. It crosses zero at the zero-node $k=1$ cloud (dotted
line), well above the causal exclusion threshold $\bc$ (dashed
line).}
\label{fig:branch1}
\end{figure}

\emph{The $k=1$ branch.}
For $k=1$, the only cloud found in the interval
$\beta\in[0.1,1.2]$ is the zero-node cloud listed in
Table~\ref{tab:clouds}. Continuing the fundamental BTZ mode
\[
\omega_{0,L}=1-0.0158114\,\ii
\]
in steps of $\Delta\beta=0.01$ gives the crossing shown in
Fig.~\ref{fig:branch1}. The complex solver locates the threshold at
\[
\beta=0.289643391219,
\]
in agreement with the independent cloud finder  well beyond the displayed precision. Beyond the crossing the mode has
$\omega_I>0$ and negative horizon-energy flux; for example, at
$\beta=0.35$,
\[
\omega=
0.939961147891
+
9.5726\times10^{-4}\,\ii .
\]
The $k=1$ instability therefore sets in at a larger coupling than the fundamental $k=4$ instability, consistent with the decrease of
the zero-node cloud threshold with increasing azimuthal number discussed in Sect.~\ref{sec:largek}.

\subsection{Persistence under mass and rotation changes}\label{sec:robustness}

To test whether the excited crossing is tied to the reference point $(J,\nu)=(0.999,0.5)$, we continued the one-node $k=4$ cloud in twelve parameter steps to four additional $(J,\nu)$ pairs. Each final cloud retains exactly one radial node and the corresponding  complex mode changes from damping below the cloud to growth above it. Table~\ref{tab:robust} lists the cloud coupling, the imaginary part of the QNM at offsets $\beta-\beta_*=\pm0.01$, and the horizon-flux combination of Eq.~(\ref{eq:flux}) on the growing side.

\begin{table*}[!t]
\caption{Persistence of the one-node $k=4$ crossing under sampled changes of the rotation and scalar mass. Offsets are measured from the cloud coupling in each row. The last column is the horizon-flux combination of Eq.~(\ref{eq:flux}) on the growing side.}
\label{tab:robust}
\centering
\small\setlength{\tabcolsep}{6pt}
\begin{tabular}{@{}ccrrrr@{}}
\toprule
$J$ & $\nu$ & $\beta_*$ & $\omega_I(-0.01)$ & $\omega_I(+0.01)$ & $\mathcal F_H$ comb. $(+0.01)$\\
\midrule
0.999 & 0.25 & 0.6344268763 & $-1.09694\!\times\!10^{-6}$ & $8.16693\!\times\!10^{-7}$ & $-0.01504761$\\
0.999 & 0.75 & 0.5156763375 & $-6.64699\!\times\!10^{-7}$ & $4.60985\!\times\!10^{-7}$ & $-0.01856886$\\
0.995 & 0.50 & 1.1849968458 & $-2.09529\!\times\!10^{-6}$ & $1.88656\!\times\!10^{-6}$ & $-0.01101271$\\
0.990 & 0.50 & 1.8454460550 & $-2.95097\!\times\!10^{-6}$ & $2.80443\!\times\!10^{-6}$ & $-0.00692002$\\
\bottomrule
\end{tabular}
\end{table*}

All four growing points have negative horizon-energy flux. A two-end integration agrees with the growing shooting frequencies within $1.2\times10^{-13}$ in absolute complex difference. Chebyshev collocation at $N=80$ independently checks the two $\nu=1/2$ cases within $4.3\times10^{-11}$; the $\nu=1/4$ and $3/4$ cases are checked by direct integration only, because the present spectral pencil is specialised to $\nu=1/2$. The residuals $|B/A|$ for all eight frequencies at the two offsets remain below $2.1\times10^{-13}$. These results establish persistence of the crossing in the sampled cases; they are not a complete phase diagram.

\raggedbottom
\section{\texorpdfstring{Large-$k$ asymptotics}{Large-k asymptotics}}\label{sec:largek}

\subsection{Numerical accumulation at $\bc$}

We computed the zero-node cloud for $k=1$, $2$, $4$, $8$, $16$, $32$, $48$, $64$, $96$, $128$, $256$, $384$, $512$, $768$ and $1024$ with the precision cloud finder. Table~\ref{tab:largek} lists a selection. $\beta_{\rm cloud}(k)$ decreases monotonically and approaches $\bc$ from above, with $v_H-1=O(1/k)$. Clouds therefore exist arbitrarily close to the exclusion threshold. Within the family of zero-node clouds, the bound Proposition~\ref{prop:stab} is asymptotically sharp as $k\to\infty$, although it is not attained at any finite $k$.

\begin{table}[!htb]
\centering
\caption{Zero-node Neumann clouds for large $k$
($J=0.999$, $\mu^2=-3/4$), compared with the two-term asymptotic
law $\bc+C_1/k+C_2/k^2$ using the closed forms
(\ref{eq:C1})--(\ref{eq:C2}). The last column gives
$\Delta\beta\equiv
\beta_{\rm cloud}-(\bc+C_1/k+C_2/k^2)$.}
\label{tab:largek}
\small
\begin{tabular}{@{}rllr@{}}
\toprule
$k$ & $\beta_{\rm cloud}$ & $v_H$ & $\Delta\beta$\\
\midrule
1    & 0.28964339122 & 1.07967 & $6.4\times10^{-2}$\\
4    & 0.15557041367 & 1.02465 & $2.8\times10^{-3}$\\
8    & 0.12777945026 & 1.01282 & $4.7\times10^{-4}$\\
16   & 0.11324343725 & 1.00656 & $7.1\times10^{-5}$\\
32   & 0.10576112267 & 1.00333 & $9.9\times10^{-6}$\\
64   & 0.10195334533 & 1.00168 & $1.3\times10^{-6}$\\
128  & 0.10003044239 & 1.00084 & $1.7\times10^{-7}$\\
256  & 0.09906387480 & 1.00042 & $2.1\times10^{-8}$\\
512  & 0.09857926133 & 1.00021 & $2.7\times10^{-9}$\\
768  & 0.09841752274 & 1.00014 & $8.0\times10^{-10}$\\
1024 & 0.09833661547 & 1.00011 & $3.4\times10^{-10}$\\
\bottomrule
\end{tabular}
\end{table}

\subsection{Near-boundary scaling and closed forms}

The accumulation can be understood analytically. For $\omega=k\Oh$ and large $k$, the cloud is localised near the conformal boundary, at $z\equiv1/r^2=O(1/k)$. We introduce the stretched variable
\[
x=k\sqrt{\delta}\,z,\qquad
\eta=\frac{1}{k\sqrt{\delta}},
\]
and expand both the radial function in powers of $\eta$ and the deviation from the causal threshold $v_H=1$ as
\begin{equation}
v_H^2(\beta)-1=\frac{\sqrt\delta\,\lambda_0}{k}+\frac{\lambda_1}{k^2}+O(k^{-3}),\label{eq:lambda}
\end{equation}
At leading order Eq.~(\ref{eq:radial}) reduces to Whittaker's equation with parameters $\kappa_W=\lambda_0/4$ and $m_W=\nu/2$. The solution that decays for $x\to\infty$ and obeys the Neumann condition at $x\to0$ exists only for
\begin{equation}
\lambda_0=2\,(2n+1-\nu),\quad R_0=x^{(1-\nu)/2}e^{-x/2}L_n^{(-\nu)}(x),\label{eq:lambda0}
\end{equation}
where $L_n^{(\alpha)}$ is a generalised Laguerre polynomial and $n$ counts the nodes. At next order, solvability yields
\begin{equation}
\lambda_1=-\frac{4\langle xR_0'^2\rangle-\lambda_0\delta\langle R_0^2\rangle-y_-\langle xR_0^2\rangle}{\langle R_0^2/x\rangle},\label{eq:lambda1}
\end{equation}
with $\langle\cdot\rangle=\int_0^\infty\cdot\,\dd x$ and $\delta$, $y_-$ evaluated at $\bc$. For $\nu=1/2$ and $n=0$ the integrals are elementary and give $\lambda_1=(\delta_c-1)/8$, where $\delta_c=\delta(\bc)$.

To convert Eq.~(\ref{eq:lambda}) into a law for $\beta_{\rm cloud}$, we expand $v_H^2$ around $\bc$. Using Eq.~(\ref{eq:vH}) and $\sqrt{D_c}\,J=1+\sqrt{D_c(1-J^2)}$,
\begin{equation}
\left.\frac{\dd v_H^2}{\dd\beta}\right|_{\bc}=\frac{J^2}{(1+\delta_c)^3}=\frac{1}{J\,D_c^{3/2}},\qquad D_c=1+\bc .\label{eq:eps1}
\end{equation}
Inverting order by order gives $\beta_{\rm cloud}=\bc+C_1/k+C_2/k^2+O(k^{-3})$ with, for zero-node clouds,
\begin{align}
C_1&=2(1-\nu)\sqrt{\delta_c}\,J\,D_c^{3/2},\label{eq:C1}\\
C_2&=J\,D_c^{3/2}\left[\lambda_1+\frac{\lambda_0^2\,\delta_c(1+4\delta_c)}{4}\right].\label{eq:C2}
\end{align}
For $J=0.999$ and $\nu=1/2$ ($\delta_c=0.0468517810551$, $\lambda_0=1$, $\lambda_1=-0.119143527368$) these give
\begin{align}
C_1&=0.248821363088,\nonumber\\
C_2&=-0.120972554407.\label{eq:C12num}
\end{align}
An independent least-squares fit of the 12 clouds with $k\ge8$, using a truncated series in $1/k$, gives
\begin{align}
C_1^{\rm fit}&=0.248821363088,\nonumber\\
C_2^{\rm fit}&=-0.120972554407.
\label{eq:C12fit}
\end{align}

\begin{figure*}[!t]
\centering
\uniformfig{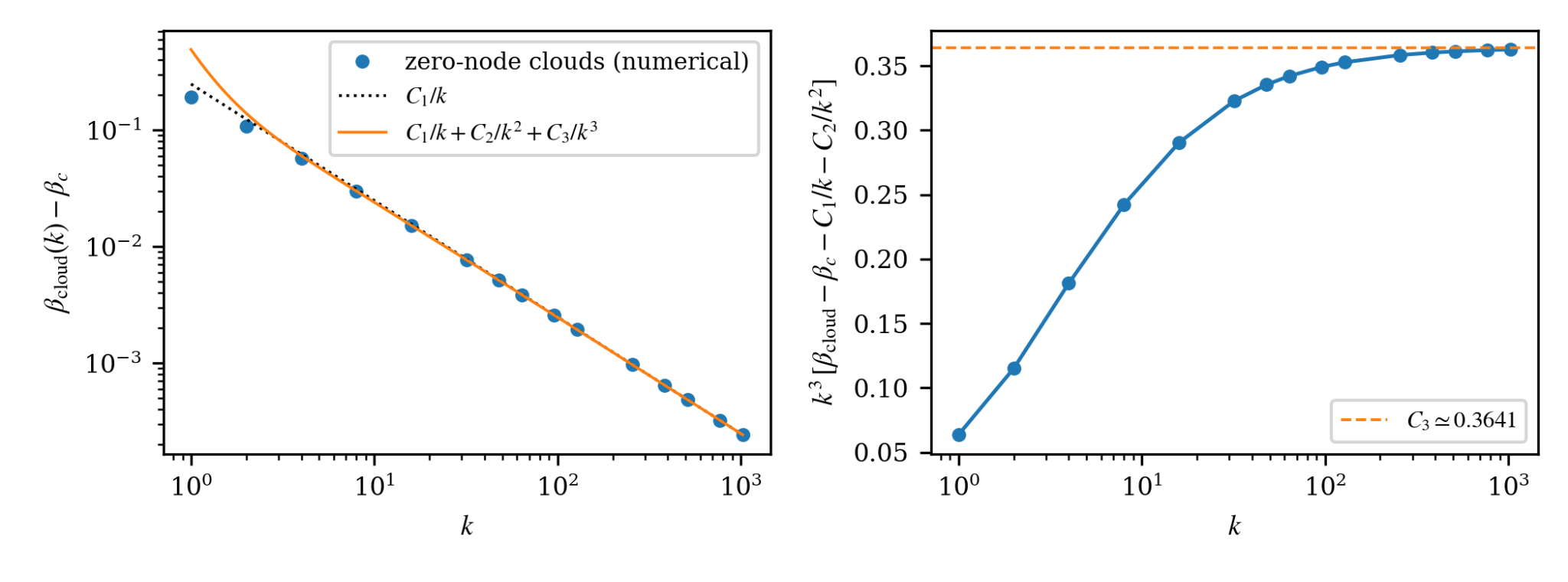}
\caption{Large-$k$ behaviour of the zero-node clouds.
Left: $\beta_{\rm cloud}(k)-\bc$ (dots) compared with $C_1/k$
and with the three-term law.
Right: the residual
$k^3[\beta_{\rm cloud}-\bc-C_1/k-C_2/k^2]$, which approaches
the constant $C_3\simeq0.3641$ (dashed line), confirming
Eqs.~(\ref{eq:C1})--(\ref{eq:C2}).}
\label{fig:largek}
\end{figure*}

The fitted coefficients agree with the analytic values to the displayed precision and yield $C_3\simeq0.3641$ for the next coefficient. Figure~\ref{fig:largek} shows the approach to $\beta_c$ and the residual multiplied by $k^3$, which tends to a constant, confirming that the error of the two-term law is $O(k^{-3})$.

The same construction applies to clouds with $n$ nodes through Eq.~(\ref{eq:lambda0}); only $\lambda_0$ and $\lambda_1$ change. For one-node clouds ($\lambda_0=5$, $\lambda_1=1.73224483054$, obtained from Eq.~(\ref{eq:lambda1})) we find $C_1=1.24410681544$ and $C_2=2.39098366417$. The two-term prediction deviates from the computed one-node clouds by $2.6\times10^{-5}$, $3.5\times10^{-6}$ and $4.7\times10^{-7}$ at $k=32,64,128$, again with a $k^{-3}$ scaling. The expansion is formal: although its predicted scaling is strongly supported by numerical data, we do not provide a rigorous remainder estimate. It has been validated numerically up to $k=1024$ for zero-node clouds and up to $k=128$ for one-node clouds.

\subsection{Suppression of the excited growth rate at large $k$}

The local cloud identity in Eq.~(\ref{eq:slope-formula}) is useful
when the imaginary part becomes too small to resolve reliably from
a finite-offset QNM calculation. For one-node clouds at
$k=4,8,16,48$ it gives
\begin{align}
\im\omega_*'(k=4)&\simeq7.42082\times10^{-5},\nonumber\\
\im\omega_*'(k=8)&\simeq6.50458\times10^{-10},\nonumber\\
\im\omega_*'(k=16)&\simeq1.87453\times10^{-21},\nonumber\\
\im\omega_*'(k=48)&\simeq1.14029\times10^{-70}.
\label{eq:small-slopes}
\end{align}
At $k=48$, $\beta_*=0.1250585318$ and the horizon amplitude relative
to the maximum cloud amplitude is $2.72469\times10^{-35}$; its square
enters the horizon term in the crossing identity. These values are
slopes computed from real-cloud integrals, not directly resolved QNM
imaginary parts at $10^{-70}$ accuracy, and no global overtone
continuation has been performed for these larger-$k$ clouds.

\section{Discussion and conclusions}\label{sec:discussion}

The results obtained above show that the superradiant behaviour of
the Lorentz-violating scalar is controlled by the causal structure of
its effective geometry rather than by that of the BTZ metric alone.
The kinetic coupling $\beta$ simultaneously reduces the propagation
speed to $c_\Phi=1/\sqrt D$, moves the scalar horizon outwards to
$h>r_+$, and lowers its angular velocity
$\Omega_h=J/(2h^2)$. The first effect dominates the competition:
$v_H=\sqrt D\,\Omega_h$ increases monotonically with $\beta$ and
reaches unity at $\beta=\beta_c$. For $v_H\le1$ the co-rotating
Killing field remains timelike throughout the scalar exterior, and
the energy identity of Sect.~\ref{sec:bound} excludes both growing
Neumann modes and nontrivial synchronised clouds. Once $v_H>1$, this
global causal protection is lost. In the presence of the reflecting
AdS boundary, repeated superradiant amplification is then no longer
excluded, although the violation of the causal bound is only a
necessary and not a sufficient condition for instability.

This provides a direct scalar counterpart of the Hawking--Reall
mechanism in Kerr--AdS \cite{Hawking1999}. In the present problem the
speed of light is replaced by the characteristic scalar speed
$c_\Phi$, and the Killing horizon by the horizon of the effective
metric. This distinction is essential: the physical geometry remains
exactly BTZ and satisfies $\Omega_HL<1$, whereas the scalar sector can
nevertheless reach $v_H>1$ because its characteristic cones are
narrower. The instability therefore originates from Lorentz violation
in the kinetic operator, rather than from a modification of the
background geometry or of the AdS boundary condition.

This mechanism is complementary to previously known routes to BTZ
superradiance. In the Robin analysis of
Ref.~\cite{Dappiaggi2018}, the spacetime geometry is unchanged and
superradiant modes arise from the choice of boundary condition. Here
the Neumann quantisation is kept fixed and the modification instead
occurs in the propagation operator. The rotating Ho\v{r}ava--AdS
background studied in Ref.~\cite{Becar2020Horava} was found to be
stable for Dirichlet and Neumann scalar perturbations, while the
Kalb--Ramond problems of
Refs.~\cite{Xia2025KR,Ding2026KRclouds} are spectrally related to the
present one through the dictionary
(\ref{eq:krdict1})--(\ref{eq:krdict2}) in their common parameter
sector. The corresponding gravitational interpretations remain,
however, different. In particular, the selected Neumann examples of
those works map to the causally protected regime, whereas the growing
branches found here occur beyond $v_H=1$. The accumulation of the
zero-node clouds at $\beta_c$ for large $k$ also parallels the
accumulation of stationary modes at the Hawking--Reall threshold in
Kerr--AdS \cite{Graf2025}.

Under the dictionary (\ref{eq:krdict1})--(\ref{eq:krdict2}), the
Neumann spectral problem considered here corresponds to the
$\xi=\pi/2$ sector of the Kalb--Ramond problem, where $\xi$ is the
Robin parameter of Ref.~\cite{Xia2025KR} ($\xi=0$ and $\xi=\pi/2$
give the Dirichlet and Neumann conditions, respectively). The parameter sets explored in those works, however, do not
cover the mapped unstable configurations found here. For example, the
fundamental $k=4$ cloud at
$\beta_*=0.155570413671$ maps to
$\ell_{\rm KR}\simeq0.15593$,
$\lambda_{\rm KR}\simeq0.93011$,
$j_{\rm KR}\simeq1.07390$,
$M_{\rm KR}=1$, and $m=4$, whereas the representative Neumann
calculations of Ref.~\cite{Xia2025KR} were performed at substantially
different background parameters and much smaller
$|\ell_{\rm KR}|$. Thus, although the scalar spectral problems are
equivalent within the common parameter sector, the unstable region
identified here was not sampled in those previous numerical studies.
In particular, the dictionary predicts that the excited Neumann
clouds found here correspond to scalar clouds in a region of the
Kalb--Ramond parameter space not explored in the existing scans. The
underlying gravitational theories and the physical interpretation of
the Lorentz-violating parameters remain, nevertheless, distinct.

The numerical spectrum makes clear that the causal and dynamical
thresholds should not be identified. For the reference parameters,
the fundamental $k=4$ branch becomes unstable at the zero-node cloud
$\beta\simeq0.15557$, above the analytic exclusion threshold
$\beta_c\simeq0.098094$, whereas the branch originating from the
first BTZ overtone crosses only later, at the one-node cloud
$\beta_*\simeq0.571375391$. The latter crossing is transverse, is
accompanied by the reversal of the horizon-energy flux, and persists
under the sampled changes of the scalar mass and black-hole rotation.
The higher-node clouds provide additional synchronised thresholds,
although their associated complex branches have not been globally
continued to the corresponding BTZ overtones.

The large-$k$ behaviour sharpens this distinction. The zero-node
cloud couplings approach the causal threshold according to
Eqs.~(\ref{eq:C1})--(\ref{eq:C2}), so that the exclusion bound is
asymptotically sharp within this family. At the same time, the
crossing slope of the excited branches becomes extremely small as
$k$ increases. The real-cloud identity shows that this suppression is
associated with the localisation of the cloud near the AdS boundary
and the resulting decrease of its horizon amplitude. Thus the
kinematic proximity of a cloud to $\beta_c$ does not imply a short
dynamical instability timescale: the threshold may approach the
causal bound while the corresponding growth becomes arbitrarily slow.
The large-$k$ expansion itself is formal and strongly supported by
the numerical data, but no rigorous remainder estimate is claimed.

The present analysis has a deliberately restricted scope. The scalar
is treated as a test field, so backreaction on both the metric and the
aether, and hence the nonlinear end state of the instability, are not
addressed. The preferred field is prescribed in the scalar problem,
although its profile is selected by the maximal-slicing and
regularity conditions adopted here and can be embedded in the known
infrared Ho\v{r}ava solution discussed in Sect.~\ref{sec:model}.
Moreover, the detailed spectral continuation was carried out at
$J=0.999$ and $\mu^2=-3/4$ and tested only at the additional parameter
points reported in Table~\ref{tab:robust}; it should therefore not be
interpreted as a complete phase diagram. The analysis has also been
restricted to $\beta\ge0$. For $-1<\beta<0$ the scalar would be
superluminal and $v_H$ would decrease, formally favouring the
causally protected regime, but the scalar horizon would move inwards
and the regularity of the prescribed aether across that horizon would
have to be reconsidered.

In summary, a direct Lorentz-violating kinetic coupling can make the
scalar sector of a rotating BTZ black hole superradiantly unstable
even though both the physical BTZ geometry and the Neumann AdS
boundary condition remain those of the standard stable problem. The
central quantity is the effective rotational parameter
$v_H=\Omega_hL/c_\Phi$: below unity it provides a rigorous causal
exclusion criterion, while above unity synchronised clouds can become
genuine zero-crossings of unstable quasinormal branches. The analytic
large-$k$ accumulation of clouds at this threshold provides an
additional connection with the Hawking--Reall picture and identifies
the causal structure of the effective scalar geometry as the key
organising principle of the instability.

Natural extensions include the nonlinear evolution and backreaction
of the unstable modes, self-consistent rotating solutions of
Einstein--aether or Ho\v{r}ava gravity in three dimensions, and the
dynamical relation between the scalar characteristic horizon and the
universal horizon \cite{Sotiriou2014,Franchini2017}. It would also be
interesting to combine the present mechanism with Robin boundary
conditions, to analyse higher-spin or gravitational perturbations,
and to investigate higher-dimensional Kerr--AdS backgrounds, where a
similar kinetic coupling could modify the scalar counterpart of the
Hawking--Reall causal threshold.
\backmatter

\section*{Statements and Declarations}

\bmhead{Funding}
The authors did not receive support from any organization for the submitted work.

\bmhead{Competing interests}
The authors have no relevant financial or non-financial interests to disclose.

\bmhead{Data availability}
The numerical data and the scripts supporting the tables and figures of this article (direct shooting, arbitrary-precision Frobenius/Taylor matching, Chebyshev collocation, cloud finding, robustness checks and symbolic verification of the analytic identities and large-$k$ coefficients) are available from the corresponding author upon reasonable request.

\begin{appendices}
\section{Slope of the branch at a cloud}\label{app:slope}

Let $R$ be the regular solution at a cloud $(\bstar,\omega_*=k\Oh(\bstar))$, normalised by $R(h)=1$; regularity at $\rho=0$ then fixes $R'(h)=[k^2/h^2+\mu^2]/F'(h)$, so that $R$ is real on $(h,\infty)$. Varying Eq.~(\ref{eq:radial}) with respect to $\beta$ along the branch $\omega(\beta)$, multiplying by $rR$, and integrating over $(h,\infty)$, the terms containing $\delta R$ combine into a total derivative by virtue of the unperturbed equation. The Neumann condition removes the boundary term at infinity. At the horizon, the variation of the exponent (\ref{eq:horizon}), $\delta\rho=-\ii\sqrt D\,\delta(\omega-k\Oh)/F'(h)$, produces the only imaginary contribution. The result is
\begin{equation}
\frac{\dd\omega}{\dd\beta}=k\frac{\dd\Oh}{\dd\beta}-\frac{\mathcal S}{\mathcal A+\ii\mathcal H},\label{eq:slope-formula}
\end{equation}
with
\begin{align}
\mathcal H&=h\sqrt D\,R(h)^2,\label{eq:H}\\
\mathcal A&=\int_h^\infty\!\dd r\,2rD\,\frac{k(\Oh-\Omega)}{F}\,R^2,\label{eq:A}\\
\mathcal S&=hF'(h)\,\partial_\beta h\,R(h)R'(h)
+k\,\frac{\dd\Oh}{\dd\beta}\,\mathcal A\nonumber\\
&\quad+\int_h^\infty\!\dd r\,r
\left[S^2R'^2+\partial_\beta V\,R^2\right].
\label{eq:S}
\end{align}
Here $V=D(\omega-k\Omega)^2/F-k^2/r^2-\mu^2$, $S(r)=a_u/r$ is the aether profile of Eq.~(\ref{eq:US}), $\partial_\beta V$ is taken at fixed $\omega$, $\partial_\beta F=-S^2$, and $\partial_\beta h=S(h)^2/F'(h)$. The integrand of $\mathcal A$ is regular at $r=h$, since $\Oh-\Omega$ vanishes there. For the Neumann falloff $R\simeq A_\infty r^{-1/2}$ the integrals converge, and their tails are added analytically.

It is useful to separate the detuning
\begin{equation}
\sigma(\beta)=\omega(\beta)-k\Oh(\beta).
\end{equation}
Equation~(\ref{eq:slope-formula}) gives
\begin{equation}
\sigma_*'=-\frac{\mathcal S}{\mathcal A+\ii\mathcal H}
=-\frac{\mathcal S\mathcal A}{\mathcal A^2+\mathcal H^2}
+\ii\frac{\mathcal S\mathcal H}{\mathcal A^2+\mathcal H^2}.
\label{eq:sigma-prime}
\end{equation}
Thus $\im\omega_*'=\im\sigma_*'$ because $k\Oh'$ is real, whereas the real parts of $\omega_*'$ and $\sigma_*'$ differ by $k\Oh'$. In particular, the number quoted in Eq.~(\ref{eq:slope}) is the full derivative $\dd\omega/\dd\beta$, not the detuning derivative.

Since $\mathcal H>0$, the sign of $\im(\dd\omega/\dd\beta)=\mathcal S\mathcal H/(\mathcal A^2+\mathcal H^2)$ is that of $\mathcal S$. At the one-node $k=4$ cloud we obtain $\mathcal H=0.91089$, $\mathcal A=5416.79$ and $\mathcal S=2390.39$, so that $\mathcal H/\mathcal A=1.6816\times10^{-4}$ and $\mathcal S/\mathcal A=0.4413$. These values are stable, to the digits quoted, under a change of the horizon offset of the integration from $10^{-9}$ to $10^{-8}$. Equation~(\ref{eq:slope-formula}) then reproduces the finite-difference slope (\ref{eq:slope}), with relative errors of $\sim10^{-8}$ in the real part and $2\times10^{-6}$ in the imaginary part. The smallness of the growth rate is thus explained by the ratio $\mathcal H/\mathcal A$: the cloud has most of its weight far from the horizon, whereas energy is exchanged only at the horizon.

There is also a local existence statement. For a nonextremal scalar horizon, $F'(h)\neq0$, the ingoing and Neumann Frobenius solutions depend analytically on $(\sigma,\beta)$; at synchronisation the regular horizon recurrence is nonsingular at the exponent $\rho=0$. Their matching determinant at an interior point is therefore analytic, and its derivative with respect to $\sigma$ at the cloud is proportional to $\mathcal A+\ii\mathcal H\neq0$ by the same Green identity. The implicit-function theorem then supplies a unique local analytic QNM branch. Since $\mathcal A>0$ and $\mathcal S>0$ at the reference cloud, Eq.~(\ref{eq:sigma-prime}) implies that sufficiently small positive $\beta-\beta_*$ gives both $\im\omega>0$ and $\re\sigma<0$, i.e. growth on the superradiant side of the threshold.

\section{\texorpdfstring{Solvability calculation for the second large-$k$ coefficient}{Solvability calculation for the second large-k coefficient}}\label{app:largek}

For completeness we give an independent boundary-layer derivation of the first two coefficients in the zero-node threshold. Let
\begin{equation}
\varrho=\sqrt{1-J^2},\qquad \theta=(J-\varrho)^{-1},\qquad z_0=\theta\varrho,
\end{equation}
so that $D_c=\theta^2$ and $z_0=\delta_c$, and define $s=1-\nu$ and $b_0=(1-z_0)/2$. Introduce $\varepsilon_k=1/k$ and the boundary-layer coordinate $\xi=\sqrt{k}/r$. With $H=h^2$, $b=1-H$, $C=J^2-\beta(1-J^2)$ and $d_\beta=v_H^2H-b$, the radial equation (\ref{eq:radial}) at synchronisation, $\omega=k\Oh$, takes the exact form
\begin{equation}
\begin{split}
P R_{\xi\xi}&+\left(P_\xi-\frac{P}{\xi}\right)R_\xi\\
&+\left[
\frac{\epsilon/\varepsilon_k-d_\beta\xi^2}{1-b\varepsilon_k\xi^2}
-\frac{\mu^2}{\xi^2}
\right]R=0,
\end{split}
\label{eq:app-exact}
\end{equation}
where
\begin{equation}
P=1-\varepsilon_k\xi^2+\frac{C}{4}\varepsilon_k^2\xi^4,
\qquad
\epsilon=v_H^2-1.
\end{equation}
Expanding
\begin{equation}
\epsilon=\varepsilon_k E_0+\varepsilon_k^2E_1+\cdots,
\qquad
d_\beta=z_0+\varepsilon_k d_1+\cdots,
\end{equation}
and writing the operator in Eq.~(\ref{eq:app-exact}) as $L_0+\varepsilon_kL_1+O(\varepsilon_k^2)$ with $R=R_0+\varepsilon_kR_1+\cdots$, the leading equation $L_0R_0=0$ has the zero-node solution
\begin{equation}
R_0=\xi^s e^{-\alpha\xi^2/2},\qquad
\alpha=\sqrt{z_0},\qquad
E_0=2\alpha s.
\label{eq:app-r0}
\end{equation}
At first order, $L_0R_1=-L_1R_0$ with
\begin{align}
\frac{L_1R_0}{R_0}
&=E_1-s^2\nonumber\\
&\quad+\left[2\alpha(s+1)+E_0b_0-d_1\right]\xi^2\nonumber\\
&\quad-z_0(1+b_0)\xi^4 .
\label{eq:app-l1}
\end{align}
The operator $L_0$ is symmetric with respect to the weight $\dd\xi/\xi$. Neumann behaviour at $\xi=0$ and Gaussian decay at infinity remove the boundary terms, so the solvability condition is
\begin{equation}
\int_0^\infty \frac{\dd\xi}{\xi}\,R_0L_1R_0=0.
\end{equation}
Using the moments
\[
\langle f\rangle\equiv\frac{\int_0^\infty fR_0^2\,\dd\xi/\xi}{\int_0^\infty R_0^2\,\dd\xi/\xi},
\]
\begin{equation}
\langle \xi^2\rangle=\frac{s}{\alpha},\qquad
\langle \xi^4\rangle=\frac{s(s+1)}{\alpha^2},
\end{equation}
one obtains
\begin{equation}
E_1=-s[1+b_0(s-1)]+\frac{s d_1}{\alpha}.
\label{eq:app-e1}
\end{equation}
Writing
\begin{equation}
\beta_{\rm cloud}=\bc+\frac{C_1}{k}+\frac{C_2}{k^2}+O(k^{-3}),
\end{equation}
and denoting by a prime the derivative with respect to $\beta$ at $\bc$, the required coefficients are
\begin{equation}
\begin{gathered}
\epsilon_c'=\frac{1}{\theta^3J},\qquad
\epsilon_c''=-\frac{3\varrho}{2\theta^5J^2},\\
d_1=d_\beta'\,C_1=\frac{J}{2\theta}\,C_1,
\end{gathered}
\end{equation}
and
\begin{equation}
E_1=\epsilon_c' C_2+\frac12\epsilon_c''C_1^2.
\end{equation}
The leading condition gives
\begin{equation}
C_1=2s\sqrt{z_0}\,\theta^3J,
\end{equation}
while substitution into Eq.~(\ref{eq:app-e1}) yields
\begin{equation}
C_2=\frac{s\theta^3J}{2}
\left[s-1+(5s-1)z_0+8sz_0^2\right].
\label{eq:app-c2}
\end{equation}

These expressions are algebraically equivalent to Eqs.~(\ref{eq:C1})--(\ref{eq:C2}). The remainder denotes the formal order of the expansion; no uniform error bound or general existence theorem is implied.

\section{Independent Chebyshev formulation}\label{app:cheb}

For the reference mass $\nu=1/2$, introduce coordinates regular at the future scalar horizon,
\begin{equation}
\dd\mathcal V=\dd T+\frac{\sqrt D}{F}\,\dd r,
\qquad
\dd\Psi=\dd\phi+\frac{\sqrt D\,\Omega}{F}\,\dd r,
\end{equation}
and write
\begin{equation}
\Phi=e^{-\ii\omega\mathcal V+\ii k\Psi}\zeta^{1/2}Y(\zeta),
\qquad \zeta=\frac{h}{r}.
\end{equation}
With $H=h^2$, $b=1-H$, $q=b/H$ and
$P=(1-\zeta^2)(1-q\zeta^2)$, the radial equation becomes
\begin{align}
P Y''
&+\left[P'+\frac{2\ii\sqrt D}{h}(\omega-k\Oh\zeta^2)\right]Y'\nonumber\\
&+\biggl[-\frac{1+q}{4}+\frac{5q}{4}\zeta^2-\frac{k^2}{h^2}\nonumber\\
&\qquad-\frac{2\ii\sqrt D\,k\Oh}{h}\zeta\biggr]Y=0 ,
\label{eq:cheb-ode}
\end{align}
which is regular at both endpoints. The transformed Neumann condition is
\begin{equation}
Y'(0)=-\ii\frac{\sqrt D}{h}\,\omega Y(0)
\label{eq:cheb-neumann}
\end{equation}
rather than $Y'(0)=0$. The frequency-dependent term comes from the ingoing phase, so imposing $Y'(0)=0$ would define a different spectral problem. At $\zeta=1$ regularity is imposed through the limiting form of Eq.~(\ref{eq:cheb-ode}).

Collocation at the Gauss--Lobatto points
\begin{equation}
\zeta_j=\frac{1-\cos(\pi j/N)}{2},\qquad j=0,\ldots,N,
\end{equation}
produces a linear generalized eigenvalue pencil
\begin{equation}
({\bf A}+\omega {\bf B}){\bf Y}=0 .
\end{equation}
The generalized eigenvalues are computed without input from shooting; shooting values are used only to identify the corresponding eigenvalue afterwards. During continuation the eigenvalue nearest the preceding point is selected while its separation from neighbouring computed eigenvalues is monitored. The discrepancy with shooting need not decrease monotonically at very large $N$, because double-precision conditioning of the differentiation matrices eventually competes with spectral truncation error.

\section{Arbitrary-precision Frobenius matching}\label{app:frobenius}

As a high-precision check, introduce
\begin{equation}
\begin{gathered}
z=\frac{r^2-H}{r^2-b},\\
H=h^2,\qquad b=1-H,\qquad d=H-b,
\end{gathered}
\end{equation}
which maps $r\in(h,\infty)$ onto $z\in(0,1)$, and define
\begin{equation}
K(z)=H-bz,\qquad
N_\omega(z)=\omega K(z)-\frac{kJ}{2}(1-z).
\end{equation}
The radial equation becomes
\begin{equation}
A_zR_{zz}+B_zR_z+C_zR=0,
\end{equation}
where
\begin{align}
A_z&=4d^2Kz^2(1-z)^2,\\
B_z&=4d^2Kz(1-z)^2,\\
C_z&=D N_\omega^2(1-z)-k^2d^2z(1-z)-\mu^2d^2Kz.
\label{eq:frob-coeff}
\end{align}
The ingoing Frobenius series at $z=0$ has exponent
\begin{equation}
p=-\ii\frac{\sqrt{DH}}{2d}(\omega-k\Oh),
\end{equation}
which coincides with $\rho$ in Eq.~(\ref{eq:horizon}), while the Neumann series at $z=1$ has exponent $(1-\nu)/2$ in $1-z$.

For a local equation
\begin{equation}
\varsigma^2\mathsf a(\varsigma)R''+\varsigma\,\mathsf b(\varsigma)R'+\mathsf c(\varsigma)R=0,
\end{equation}
with $\varsigma=z$ at the horizon and $\varsigma=1-z$ at the boundary,
$\mathsf a(\varsigma)=\sum_j\mathsf a_j\varsigma^j$, $\mathsf b(\varsigma)=\sum_j\mathsf b_j\varsigma^j$,
$\mathsf c(\varsigma)=\sum_j\mathsf c_j\varsigma^j$, and
\begin{equation}
R=\varsigma^\gamma\sum_{n=0}^\infty u_n\varsigma^n,\qquad u_0=1,
\end{equation}
substitution gives
\begin{align}
\mathcal D_n&=\mathsf a_0(\gamma+n)(\gamma+n-1)
+\mathsf b_0(\gamma+n)+\mathsf c_0,\nonumber\\
u_n&=-\frac{1}{\mathcal D_n}
\sum_{j=1}^n
\left[\mathsf a_jv_j(v_j-1)+\mathsf b_jv_j+\mathsf c_j\right]u_{n-j},\nonumber\\
v_j&=\gamma+n-j .
\label{eq:frob-recur}
\end{align}
For the polynomial coefficients (\ref{eq:frob-coeff}) only finitely many terms contribute at each order.

The horizon and boundary solutions are propagated, when necessary, through overlapping Taylor expansions and matched at an interior point $z_m$ by their logarithmic derivatives,
\begin{equation}
{\cal M}(\omega)=
\left.\frac{R_H'}{R_H}\right|_{z_m}
-
\left.\frac{R_N'}{R_N}\right|_{z_m}.
\end{equation}
Quasinormal frequencies satisfy ${\cal M}(\omega)=0$. Working precision, truncation order and matching point are varied independently; the reported benchmark digits are retained only when stable under these changes. At $\beta=0$ this solver reproduces the exact BTZ frequencies in Table~\ref{tab:btz} below $10^{-25}$. Agreement among this construction, direct integration and Chebyshev collocation is numerical evidence rather than a certified error enclosure.

\end{appendices}


\begin{thebibliography}{34}
\ifx \bisbn   \undefined \def \bisbn  #1{ISBN #1}\fi
\ifx \binits  \undefined \def \binits#1{#1}\fi
\ifx \bauthor  \undefined \def \bauthor#1{#1}\fi
\ifx \batitle  \undefined \def \batitle#1{#1}\fi
\ifx \bjtitle  \undefined \def \bjtitle#1{#1}\fi
\ifx \bvolume  \undefined \def \bvolume#1{\textbf{#1}}\fi
\ifx \byear  \undefined \def \byear#1{#1}\fi
\ifx \bissue  \undefined \def \bissue#1{#1}\fi
\ifx \bfpage  \undefined \def \bfpage#1{#1}\fi
\ifx \blpage  \undefined \def \blpage #1{#1}\fi
\ifx \burl  \undefined \def \burl#1{\textsf{#1}}\fi
\ifx \doiurl  \undefined \def \doiurl#1{\url{https://doi.org/#1}}\fi
\ifx \betal  \undefined \def \betal{\textit{et al.}}\fi
\ifx \binstitute  \undefined \def \binstitute#1{#1}\fi
\ifx \binstitutionaled  \undefined \def \binstitutionaled#1{#1}\fi
\ifx \bctitle  \undefined \def \bctitle#1{#1}\fi
\ifx \beditor  \undefined \def \beditor#1{#1}\fi
\ifx \bpublisher  \undefined \def \bpublisher#1{#1}\fi
\ifx \bbtitle  \undefined \def \bbtitle#1{#1}\fi
\ifx \bedition  \undefined \def \bedition#1{#1}\fi
\ifx \bseriesno  \undefined \def \bseriesno#1{#1}\fi
\ifx \blocation  \undefined \def \blocation#1{#1}\fi
\ifx \bsertitle  \undefined \def \bsertitle#1{#1}\fi
\ifx \bsnm \undefined \def \bsnm#1{#1}\fi
\ifx \bsuffix \undefined \def \bsuffix#1{#1}\fi
\ifx \bparticle \undefined \def \bparticle#1{#1}\fi
\ifx \barticle \undefined \def \barticle#1{#1}\fi
\bibcommenthead
\ifx \bconfdate \undefined \def \bconfdate #1{#1}\fi
\ifx \botherref \undefined \def \botherref #1{#1}\fi
\ifx \url \undefined \def \url#1{\textsf{#1}}\fi
\ifx \bchapter \undefined \def \bchapter#1{#1}\fi
\ifx \bbook \undefined \def \bbook#1{#1}\fi
\ifx \bcomment \undefined \def \bcomment#1{#1}\fi
\ifx \oauthor \undefined \def \oauthor#1{#1}\fi
\ifx \citeauthoryear \undefined \def \citeauthoryear#1{#1}\fi
\ifx \endbibitem  \undefined \def \endbibitem {}\fi
\ifx \bconflocation  \undefined \def \bconflocation#1{#1}\fi
\ifx \arxivurl  \undefined \def \arxivurl#1{\textsf{#1}}\fi
\csname PreBibitemsHook\endcsname

\bibitem[\protect\citeauthoryear{Cardoso et~al.}{2004}]{Cardoso2004bomb}
\begin{barticle}
\bauthor{\bsnm{Cardoso}, \binits{V.}},
\bauthor{\bsnm{Dias}, \binits{O.J.C.}},
\bauthor{\bsnm{Lemos}, \binits{J.P.S.}},
\bauthor{\bsnm{Yoshida}, \binits{S.}}:
\batitle{The black hole bomb and superradiant instabilities}.
\bjtitle{Phys. Rev. D}
\bvolume{70},
\bfpage{044039}
(\byear{2004})
\doiurl{10.1103/PhysRevD.70.044039}
{\href{https://arxiv.org/abs/hep-th/0404096}{{hep-th/0404096}}}.
\bcomment{Erratum: Phys. Rev. D 70, 049903 (2004)}
\end{barticle}
\endbibitem

\bibitem[\protect\citeauthoryear{Brito et~al.}{2020}]{Brito2020superradiance}
\begin{bbook}
\bauthor{\bsnm{Brito}, \binits{R.}},
\bauthor{\bsnm{Cardoso}, \binits{V.}},
\bauthor{\bsnm{Pani}, \binits{P.}}:
\bbtitle{Superradiance: New Frontiers in Black Hole Physics}.
\bsertitle{Lecture Notes in Physics},
vol. \bseriesno{971}.
\bpublisher{Springer},
\blocation{Cham}
(\byear{2020}).
\doiurl{10.1007/978-3-030-46622-0}
\end{bbook}
\endbibitem

\bibitem[\protect\citeauthoryear{Hawking and Reall}{2000}]{Hawking1999}
\begin{barticle}
\bauthor{\bsnm{Hawking}, \binits{S.W.}},
\bauthor{\bsnm{Reall}, \binits{H.S.}}:
\batitle{Charged and rotating {AdS} black holes and their {CFT} duals}.
\bjtitle{Phys. Rev. D}
\bvolume{61},
\bfpage{024014}
(\byear{2000})
\doiurl{10.1103/PhysRevD.61.024014}
{\href{https://arxiv.org/abs/hep-th/9908109}{{hep-th/9908109}}}
\end{barticle}
\endbibitem

\bibitem[\protect\citeauthoryear{Graf}{2025}]{Graf2025}
\begin{botherref}
\oauthor{\bsnm{Graf}, \binits{O.}}:
Stationary gravitational modes on {Kerr}-anti-de {Sitter} spacetimes.
arXiv e-prints
(2025)
{\href{https://arxiv.org/abs/2506.18524}{{2506.18524}}}.
arXiv:2506.18524 [gr-qc]
\end{botherref}
\endbibitem

\bibitem[\protect\citeauthoryear{Ba{\~n}ados et~al.}{1992}]{BTZ1992}
\begin{barticle}
\bauthor{\bsnm{Ba{\~n}ados}, \binits{M.}},
\bauthor{\bsnm{Teitelboim}, \binits{C.}},
\bauthor{\bsnm{Zanelli}, \binits{J.}}:
\batitle{The black hole in three-dimensional space-time}.
\bjtitle{Phys. Rev. Lett.}
\bvolume{69},
\bfpage{1849}--\blpage{1851}
(\byear{1992})
\doiurl{10.1103/PhysRevLett.69.1849}
{\href{https://arxiv.org/abs/hep-th/9204099}{{hep-th/9204099}}}
\end{barticle}
\endbibitem

\bibitem[\protect\citeauthoryear{Ba{\~n}ados et~al.}{1993}]{BHTZ1993}
\begin{barticle}
\bauthor{\bsnm{Ba{\~n}ados}, \binits{M.}},
\bauthor{\bsnm{Henneaux}, \binits{M.}},
\bauthor{\bsnm{Teitelboim}, \binits{C.}},
\bauthor{\bsnm{Zanelli}, \binits{J.}}:
\batitle{Geometry of the (2+1) black hole}.
\bjtitle{Phys. Rev. D}
\bvolume{48},
\bfpage{1506}--\blpage{1525}
(\byear{1993})
\doiurl{10.1103/PhysRevD.48.1506}
{\href{https://arxiv.org/abs/gr-qc/9302012}{{gr-qc/9302012}}}
\end{barticle}
\endbibitem

\bibitem[\protect\citeauthoryear{Berti et~al.}{2009}]{Berti2009}
\begin{barticle}
\bauthor{\bsnm{Berti}, \binits{E.}},
\bauthor{\bsnm{Cardoso}, \binits{V.}},
\bauthor{\bsnm{Starinets}, \binits{A.O.}}:
\batitle{Quasinormal modes of black holes and black branes}.
\bjtitle{Class. Quant. Grav.}
\bvolume{26},
\bfpage{163001}
(\byear{2009})
\doiurl{10.1088/0264-9381/26/16/163001}
{\href{https://arxiv.org/abs/0905.2975}{{0905.2975}}}
\end{barticle}
\endbibitem

\bibitem[\protect\citeauthoryear{Konoplya and Zhidenko}{2011}]{Konoplya2011}
\begin{barticle}
\bauthor{\bsnm{Konoplya}, \binits{R.A.}},
\bauthor{\bsnm{Zhidenko}, \binits{A.}}:
\batitle{Quasinormal modes of black holes: from astrophysics to string theory}.
\bjtitle{Rev. Mod. Phys.}
\bvolume{83},
\bfpage{793}--\blpage{836}
(\byear{2011})
\doiurl{10.1103/RevModPhys.83.793}
{\href{https://arxiv.org/abs/1102.4014}{{1102.4014}}}
\end{barticle}
\endbibitem

\bibitem[\protect\citeauthoryear{Cardoso and Lemos}{2001}]{Cardoso2001BTZ}
\begin{barticle}
\bauthor{\bsnm{Cardoso}, \binits{V.}},
\bauthor{\bsnm{Lemos}, \binits{J.P.S.}}:
\batitle{Scalar, electromagnetic and {Weyl} perturbations of {BTZ} black holes:
  quasinormal modes}.
\bjtitle{Phys. Rev. D}
\bvolume{63},
\bfpage{124015}
(\byear{2001})
\doiurl{10.1103/PhysRevD.63.124015}
{\href{https://arxiv.org/abs/gr-qc/0101052}{{gr-qc/0101052}}}
\end{barticle}
\endbibitem

\bibitem[\protect\citeauthoryear{Birmingham}{2001}]{Birmingham2001}
\begin{barticle}
\bauthor{\bsnm{Birmingham}, \binits{D.}}:
\batitle{Choptuik scaling and quasinormal modes in the {AdS/CFT}
  correspondence}.
\bjtitle{Phys. Rev. D}
\bvolume{64},
\bfpage{064024}
(\byear{2001})
\doiurl{10.1103/PhysRevD.64.064024}
{\href{https://arxiv.org/abs/hep-th/0101194}{{hep-th/0101194}}}
\end{barticle}
\endbibitem

\bibitem[\protect\citeauthoryear{Dappiaggi et~al.}{2018}]{Dappiaggi2018}
\begin{barticle}
\bauthor{\bsnm{Dappiaggi}, \binits{C.}},
\bauthor{\bsnm{Ferreira}, \binits{H.R.C.}},
\bauthor{\bsnm{Herdeiro}, \binits{C.A.R.}}:
\batitle{Superradiance in the {BTZ} black hole with {Robin} boundary
  conditions}.
\bjtitle{Phys. Lett. B}
\bvolume{778},
\bfpage{146}--\blpage{154}
(\byear{2018})
\doiurl{10.1016/j.physletb.2018.01.018}
{\href{https://arxiv.org/abs/1710.08039}{{1710.08039}}}
\end{barticle}
\endbibitem

\bibitem[\protect\citeauthoryear{Chen et~al.}{2023}]{Chen2023bumblebee}
\begin{barticle}
\bauthor{\bsnm{Chen}, \binits{C.}},
\bauthor{\bsnm{Pan}, \binits{Q.}},
\bauthor{\bsnm{Jing}, \binits{J.}}:
\batitle{Quasinormal modes of a scalar perturbation around a rotating
  {BTZ}-like black hole in {Einstein}-bumblebee gravity}.
\bjtitle{Phys. Lett. B}
\bvolume{846},
\bfpage{138186}
(\byear{2023})
\doiurl{10.1016/j.physletb.2023.138186}
{\href{https://arxiv.org/abs/2302.05861}{{2302.05861}}}
\end{barticle}
\endbibitem

\bibitem[\protect\citeauthoryear{Xia et~al.}{2026}]{Xia2025KR}
\begin{barticle}
\bauthor{\bsnm{Xia}, \binits{Z.-W.}},
\bauthor{\bsnm{Long}, \binits{S.}},
\bauthor{\bsnm{Gong}, \binits{H.}},
\bauthor{\bsnm{Pan}, \binits{Q.}},
\bauthor{\bsnm{Jing}, \binits{J.}}:
\batitle{Scalar perturbation around a rotating {Kalb--Ramond} {BTZ} black
  hole}.
\bjtitle{Sci. China Phys. Mech. Astron.}
\bvolume{69},
\bfpage{260411}
(\byear{2026})
\doiurl{10.1007/s11433-025-2921-y}
{\href{https://arxiv.org/abs/2511.00784}{{2511.00784}}}
\end{barticle}
\endbibitem

\bibitem[\protect\citeauthoryear{Ding et~al.}{2026}]{Ding2026KRclouds}
\begin{botherref}
\oauthor{\bsnm{Ding}, \binits{R.}},
\oauthor{\bsnm{Quan}, \binits{F.}},
\oauthor{\bsnm{Xia}, \binits{Z.-W.}},
\oauthor{\bsnm{Pan}, \binits{Q.}},
\oauthor{\bsnm{Jing}, \binits{J.}}:
Stationary scalar clouds around a rotating {Kalb-Ramond} {BTZ} black hole.
arXiv e-prints
(2026)
{\href{https://arxiv.org/abs/2606.09694}{{2606.09694}}}.
arXiv:2606.09694 [gr-qc]
\end{botherref}
\endbibitem

\bibitem[\protect\citeauthoryear{Mattingly}{2005}]{Mattingly2005}
\begin{barticle}
\bauthor{\bsnm{Mattingly}, \binits{D.}}:
\batitle{Modern tests of {Lorentz} invariance}.
\bjtitle{Living Rev. Rel.}
\bvolume{8},
\bfpage{5}
(\byear{2005})
\doiurl{10.12942/lrr-2005-5}
{\href{https://arxiv.org/abs/gr-qc/0502097}{{gr-qc/0502097}}}
\end{barticle}
\endbibitem

\bibitem[\protect\citeauthoryear{Colladay and
  Kosteleck{\'y}}{1998}]{Colladay1998}
\begin{barticle}
\bauthor{\bsnm{Colladay}, \binits{D.}},
\bauthor{\bsnm{Kosteleck{\'y}}, \binits{V.A.}}:
\batitle{{Lorentz}-violating extension of the standard model}.
\bjtitle{Phys. Rev. D}
\bvolume{58},
\bfpage{116002}
(\byear{1998})
\doiurl{10.1103/PhysRevD.58.116002}
{\href{https://arxiv.org/abs/hep-ph/9809521}{{hep-ph/9809521}}}
\end{barticle}
\endbibitem

\bibitem[\protect\citeauthoryear{Edwards and
  Kosteleck{\'y}}{2018}]{Edwards2018}
\begin{barticle}
\bauthor{\bsnm{Edwards}, \binits{B.R.}},
\bauthor{\bsnm{Kosteleck{\'y}}, \binits{V.A.}}:
\batitle{{Riemann-Finsler} geometry and {Lorentz}-violating scalar fields}.
\bjtitle{Phys. Lett. B}
\bvolume{786},
\bfpage{319}--\blpage{326}
(\byear{2018})
\doiurl{10.1016/j.physletb.2018.10.011}
{\href{https://arxiv.org/abs/1809.05535}{{1809.05535}}}
\end{barticle}
\endbibitem

\bibitem[\protect\citeauthoryear{Erdas}{2024}]{Erdas2024}
\begin{barticle}
\bauthor{\bsnm{Erdas}, \binits{A.}}:
\batitle{Casimir effect of a doubly {Lorentz}-violating scalar in magnetic
  field}.
\bjtitle{Int. J. Mod. Phys. A}
\bvolume{39}(\bissue{32}),
\bfpage{2450141}
(\byear{2024})
\doiurl{10.1142/S0217751X24501410}
{\href{https://arxiv.org/abs/2408.13188}{{2408.13188}}}
\end{barticle}
\endbibitem

\bibitem[\protect\citeauthoryear{Jacobson and Mattingly}{2001}]{Jacobson2001}
\begin{barticle}
\bauthor{\bsnm{Jacobson}, \binits{T.}},
\bauthor{\bsnm{Mattingly}, \binits{D.}}:
\batitle{Gravity with a dynamical preferred frame}.
\bjtitle{Phys. Rev. D}
\bvolume{64},
\bfpage{024028}
(\byear{2001})
\doiurl{10.1103/PhysRevD.64.024028}
{\href{https://arxiv.org/abs/gr-qc/0007031}{{gr-qc/0007031}}}
\end{barticle}
\endbibitem

\bibitem[\protect\citeauthoryear{Jacobson}{2007}]{Jacobson2008}
\begin{barticle}
\bauthor{\bsnm{Jacobson}, \binits{T.}}:
\batitle{{Einstein}-aether gravity: a status report}.
\bjtitle{PoS}
\bvolume{QG-PH},
\bfpage{020}
(\byear{2007})
{\href{https://arxiv.org/abs/0801.1547}{{0801.1547}}}
\end{barticle}
\endbibitem

\bibitem[\protect\citeauthoryear{Ho{\v r}ava}{2009}]{Horava2009}
\begin{barticle}
\bauthor{\bsnm{Ho{\v r}ava}, \binits{P.}}:
\batitle{Quantum gravity at a {Lifshitz} point}.
\bjtitle{Phys. Rev. D}
\bvolume{79},
\bfpage{084008}
(\byear{2009})
\doiurl{10.1103/PhysRevD.79.084008}
{\href{https://arxiv.org/abs/0901.3775}{{0901.3775}}}
\end{barticle}
\endbibitem

\bibitem[\protect\citeauthoryear{Blas et~al.}{2010}]{Blas2010}
\begin{barticle}
\bauthor{\bsnm{Blas}, \binits{D.}},
\bauthor{\bsnm{Pujol{\`a}s}, \binits{O.}},
\bauthor{\bsnm{Sibiryakov}, \binits{S.}}:
\batitle{A healthy extension of {Ho{\v r}ava} gravity}.
\bjtitle{Phys. Rev. Lett.}
\bvolume{104},
\bfpage{181302}
(\byear{2010})
\doiurl{10.1103/PhysRevLett.104.181302}
{\href{https://arxiv.org/abs/0909.3525}{{0909.3525}}}
\end{barticle}
\endbibitem

\bibitem[\protect\citeauthoryear{Franchini et~al.}{2017}]{Franchini2017}
\begin{barticle}
\bauthor{\bsnm{Franchini}, \binits{N.}},
\bauthor{\bsnm{Saravani}, \binits{M.}},
\bauthor{\bsnm{Sotiriou}, \binits{T.P.}}:
\batitle{Black hole horizons at the extremal limit in {Lorentz}-violating
  gravity}.
\bjtitle{Phys. Rev. D}
\bvolume{96},
\bfpage{104044}
(\byear{2017})
\doiurl{10.1103/PhysRevD.96.104044}
{\href{https://arxiv.org/abs/1707.09283}{{1707.09283}}}
\end{barticle}
\endbibitem

\bibitem[\protect\citeauthoryear{Sotiriou et~al.}{2014}]{Sotiriou2014}
\begin{barticle}
\bauthor{\bsnm{Sotiriou}, \binits{T.P.}},
\bauthor{\bsnm{Vega}, \binits{I.}},
\bauthor{\bsnm{Vernieri}, \binits{D.}}:
\batitle{Rotating black holes in three-dimensional {Ho{\v r}ava} gravity}.
\bjtitle{Phys. Rev. D}
\bvolume{90},
\bfpage{044046}
(\byear{2014})
\doiurl{10.1103/PhysRevD.90.044046}
{\href{https://arxiv.org/abs/1405.3715}{{1405.3715}}}
\end{barticle}
\endbibitem

\bibitem[\protect\citeauthoryear{Ding}{2017}]{Ding2017aether}
\begin{barticle}
\bauthor{\bsnm{Ding}, \binits{C.}}:
\batitle{Quasinormal ringing of black holes in {Einstein} aether theory}.
\bjtitle{Phys. Rev. D}
\bvolume{96},
\bfpage{104021}
(\byear{2017})
\doiurl{10.1103/PhysRevD.96.104021}
{\href{https://arxiv.org/abs/1707.06747}{{1707.06747}}}
\end{barticle}
\endbibitem

\bibitem[\protect\citeauthoryear{Xiong et~al.}{2022}]{Xiong2022}
\begin{barticle}
\bauthor{\bsnm{Xiong}, \binits{W.}},
\bauthor{\bsnm{Liu}, \binits{P.}},
\bauthor{\bsnm{Zhang}, \binits{C.-Y.}},
\bauthor{\bsnm{Niu}, \binits{C.}}:
\batitle{Quasi-normal modes of the {Einstein-Maxwell}-aether black hole}.
\bjtitle{Phys. Rev. D}
\bvolume{106},
\bfpage{064057}
(\byear{2022})
\doiurl{10.1103/PhysRevD.106.064057}
{\href{https://arxiv.org/abs/2112.12523}{{2112.12523}}}
\end{barticle}
\endbibitem

\bibitem[\protect\citeauthoryear{Lasky and Doneva}{2010}]{Lasky2010}
\begin{barticle}
\bauthor{\bsnm{Lasky}, \binits{P.D.}},
\bauthor{\bsnm{Doneva}, \binits{D.D.}}:
\batitle{Stability and quasinormal modes of black holes in tensor-vector-scalar
  theory: scalar field perturbations}.
\bjtitle{Phys. Rev. D}
\bvolume{82},
\bfpage{124068}
(\byear{2010})
\doiurl{10.1103/PhysRevD.82.124068}
{\href{https://arxiv.org/abs/1011.0747}{{1011.0747}}}
\end{barticle}
\endbibitem

\bibitem[\protect\citeauthoryear{Magalh{\~a}es et~al.}{2026}]{Magalhaes2026}
\begin{barticle}
\bauthor{\bsnm{Magalh{\~a}es}, \binits{R.B.}},
\bauthor{\bsnm{Lessa}, \binits{L.A.}},
\bauthor{\bsnm{Casana}, \binits{R.}}:
\batitle{Non-minimal matter sector couplings in {Lorentz}-violating gravity:
  self-consistent traversable wormholes and quasinormal modes}.
\bjtitle{Phys. Rev. D}
\bvolume{113},
\bfpage{124018}
(\byear{2026})
\doiurl{10.1103/pcbc-y8d7}
{\href{https://arxiv.org/abs/2507.03188}{{2507.03188}}}
\end{barticle}
\endbibitem

\bibitem[\protect\citeauthoryear{Ding et~al.}{2015}]{Ding2015charged}
\begin{barticle}
\bauthor{\bsnm{Ding}, \binits{C.}},
\bauthor{\bsnm{Wang}, \binits{A.}},
\bauthor{\bsnm{Wang}, \binits{X.}}:
\batitle{Charged {Einstein}-aether black holes and {Smarr} formula}.
\bjtitle{Phys. Rev. D}
\bvolume{92},
\bfpage{084055}
(\byear{2015})
\doiurl{10.1103/PhysRevD.92.084055}
{\href{https://arxiv.org/abs/1507.06618}{{1507.06618}}}
\end{barticle}
\endbibitem

\bibitem[\protect\citeauthoryear{Foster}{2005}]{Foster2005}
\begin{barticle}
\bauthor{\bsnm{Foster}, \binits{B.Z.}}:
\batitle{Metric redefinitions in {Einstein}-aether theory}.
\bjtitle{Phys. Rev. D}
\bvolume{72},
\bfpage{044017}
(\byear{2005})
\doiurl{10.1103/PhysRevD.72.044017}
{\href{https://arxiv.org/abs/gr-qc/0502066}{{gr-qc/0502066}}}
\end{barticle}
\endbibitem

\bibitem[\protect\citeauthoryear{Balakin and Shakirzyanov}{2024}]{Balakin2024}
\begin{barticle}
\bauthor{\bsnm{Balakin}, \binits{A.B.}},
\bauthor{\bsnm{Shakirzyanov}, \binits{A.F.}}:
\batitle{The extended {Einstein-Maxwell}-aether-axion theory: effective metric
  as an instrument of the aetheric control over the axion dynamics}.
\bjtitle{Grav. Cosmol.}
\bvolume{30},
\bfpage{57}--\blpage{67}
(\byear{2024})
\doiurl{10.1134/S020228932401002X}
{\href{https://arxiv.org/abs/2311.04249}{{2311.04249}}}
\end{barticle}
\endbibitem

\bibitem[\protect\citeauthoryear{B{\'e}car et~al.}{2020}]{Becar2020Horava}
\begin{barticle}
\bauthor{\bsnm{B{\'e}car}, \binits{R.}},
\bauthor{\bsnm{Gonz{\'a}lez}, \binits{P.A.}},
\bauthor{\bsnm{Papantonopoulos}, \binits{E.}},
\bauthor{\bsnm{V{\'a}squez}, \binits{Y.}}:
\batitle{Quasinormal modes of three-dimensional rotating {Ho{\v r}ava} {AdS}
  black hole and the approach to thermal equilibrium}.
\bjtitle{Eur. Phys. J. C}
\bvolume{80},
\bfpage{600}
(\byear{2020})
\doiurl{10.1140/epjc/s10052-020-8169-2}
{\href{https://arxiv.org/abs/1906.06654}{{1906.06654}}}
\end{barticle}
\endbibitem

\bibitem[\protect\citeauthoryear{Ishibashi and Wald}{2004}]{Ishibashi2004}
\begin{barticle}
\bauthor{\bsnm{Ishibashi}, \binits{A.}},
\bauthor{\bsnm{Wald}, \binits{R.M.}}:
\batitle{Dynamics in non-globally-hyperbolic static spacetimes {III}: anti-de
  {Sitter} spacetime}.
\bjtitle{Class. Quant. Grav.}
\bvolume{21},
\bfpage{2981}--\blpage{3014}
(\byear{2004})
\doiurl{10.1088/0264-9381/21/12/012}
{\href{https://arxiv.org/abs/hep-th/0402184}{{hep-th/0402184}}}
\end{barticle}
\endbibitem

\bibitem[\protect\citeauthoryear{Jansen}{2017}]{Jansen2017}
\begin{barticle}
\bauthor{\bsnm{Jansen}, \binits{A.}}:
\batitle{Overdamped modes in {Schwarzschild}-de {Sitter} and a {Mathematica}
  package for the numerical computation of quasinormal modes}.
\bjtitle{Eur. Phys. J. Plus}
\bvolume{132},
\bfpage{546}
(\byear{2017})
\doiurl{10.1140/epjp/i2017-11825-9}
{\href{https://arxiv.org/abs/1709.09178}{{1709.09178}}}
\end{barticle}
\endbibitem

\end{thebibliography}
\end{document}